\def\doublecolumn{1} % double column = 1, single column = 0
\if 1\doublecolumn
  \documentclass[10pt,journal,journal]{IEEEtran}
\else
  \documentclass[12pt, journal, journal, onecolumn]{IEEEtran}
\fi

\def\blind{1} % d-blind = 0 s-blind = 1

\usepackage{mypackage}
\usepackage{tikz}
\usetikzlibrary{arrows.meta,positioning,calc}

\crefname{assumption}{Assumption}{Assumptions}
\Crefname{assumption}{Assumption}{Assumptions}
\crefname{algocf}{Algorithm}{Algorithms}
\Crefname{algocf}{Algorithm}{Algorithms}

\newcommand{\E}{\mathbb{E}}
\newcommand{\Rset}{\mathbb{R}}
\newcommand{\vecop}{\mathop{\mathrm{vec}}}
\newcommand{\matop}{\mathop{\mathrm{mat}}}
\newcommand{\blkdiag}{\mathop{\mathrm{blkdiag}}}
\newcommand{\range}{\mathop{\mathrm{range}}}
\newcommand{\SNR}{\mathrm{SNR}}
\newcommand{\Icg}{I_{\mathrm{cg}}}
\newcommand{\NL}{N_{\mathrm{L}}}

\newcommand{\dkl}{D_{\mathrm{KL}}}
\newcommand{\Pin}{\bPhi_\ell^{\mathrm{in}}}
\newcommand{\Pout}{\bPhi_\ell^{\mathrm{out}}}
\newcommand{\rin}{r_\ell^{\mathrm{in}}}
\newcommand{\rout}{r_\ell^{\mathrm{out}}}
\newcommand{\zcen}{\bz^{\mathrm{cen}}}
\newcommand{\Amax}{A_{\max}}
\newcommand{\psimax}{\psi_{\max}}
\newcommand{\Cnu}{\mathcal{C}_\nu}
\providecommand{\balpha}{\pmb{\alpha}}
\providecommand{\bzeta}{\pmb{\zeta}}
\definecolor{algnew}{RGB}{255,236,179}

\providecommand{\bpsi}{\pmb{\psi}}

\newcommand{\AirSNPG}{{\textsf{AirSNPG}}\xspace}
\begin{document}

\title{
    \AirSNPG: Over-the-Air Sketched Natural Policy Gradient for Communication-Efficient Federated Reinforcement Learning
}

\if 1\blind
\author{Jonggyu Jang,~\IEEEmembership{Member,~IEEE}, Hyeonsu Lyu,~\IEEEmembership{Member,~IEEE}, and Hyeonho Noh,~\IEEEmembership{Member,~IEEE}
    \thanks{
    J. Jang is with the Department of Electronics Engineering, Chungnam National University, Daejeon 34134, Republic of Korea (e-mail: jgjang@cnu.ac.kr).
    H. Lyu is with the Institute of New Media and Communications, Seoul 08826, Republic of Korea (e-mail: hs.lyu@snu.ac.kr).
    H. Noh is with the Department of Information and Communication Engineering, Hanbat National University, Republic of Korea (e-mail: hhnoh@hanbat.ac.kr). 
    The corresponding author is H. Noh.
    }
}
\else
\author{Anonymous Submission
    }
\fi
\maketitle

\begin{abstract}
In federated reinforcement learning (FRL), the convergence speed typically increases linearly with the number of agents, known as the \emph{linear speedup}.
However, over wireless links, the communication overhead also increases with the number of agents.
For first-order methods, this overhead can be reduced by over-the-air computation, in which all agents transmit simultaneously, and the server receives the noisy sum of their signals.
Furthermore, with a shared random sketch, the uplink is $L\ll d$ symbols per round for $d$ policy parameters, regardless of the number of agents.
Meanwhile, the convergence of FRL is further stabilized by natural policy gradient (NPG), in which each update multiplies the policy gradient by the inverse Fisher information matrix (FIM) with $d^2$ entries.
However, the above approach does not extend to NPG, since the sketch of the inverse FIM is not the inverse of the sketched FIM.
Thus, among the directions in the subspace of the sketch, a natural gradient that is sketched after the inversion does not in general maximize the policy improvement within the Kullback--Leibler budget of NPG.
Moreover, the linear speedup of NPG with a sketched uplink and receiver noise has not been established.
To address these challenges, we propose \AirSNPG, in which each agent locally solves the NPG problem within the subspace spanned by the sketch, and all agents transmit the $L$ coefficients of their solutions in a single over-the-air transmission.
The sketch is a Kronecker product for each layer of the policy network, and the receiver noise, added after the local inversion, acts as an additional damping of the sketched FIM.
We show that \AirSNPG preserves the linear speedup with up to $K=\mathcal{O}(\varepsilon^{-1/2})$ agents for a target accuracy $\varepsilon$.
On four MuJoCo environments, \AirSNPG transmits $1.2$ to $1.6\%$ of the number of policy parameters per round and attains a higher return than the baselines with the same uplink and than the uncompressed baselines with the same transmit energy per round.
\end{abstract}


\section{Introduction}

\IEEEPARstart{E}{very} generation of wireless networks has broadened the services that it supports, and the framework for the sixth generation (6G)~\cite{itu2023imt2030} defines artificial intelligence (AI) and communication as a new usage scenario, in which the network supports the distributed training and inference of AI models at the edge~\cite{letaief2019roadmap,letaief2022edge}.
This demand grows with the number of wireless agents, such as robots, vehicles, and base stations, that learn their control policies by deep reinforcement learning (DRL).
Recently, DRL has reached human-level control in video games~\cite{mnih2015human} and has been applied to autonomous driving~\cite{kiran2022deep} and to the control of wireless networks~\cite{luong2019applications,jang20_drl}.
However, the convergence of DRL is slow when a single agent collects all trajectories and trains the policy by itself.
To address this issue, federated reinforcement learning (FRL) enables multiple agents to collaboratively train a common policy network by combining federated learning (FL) and reinforcement learning (RL), where an edge server aggregates the local updates without accessing the trajectories of the agents~\cite{khodadadian2022frl,jin2022frl,fan2021fault}.
Unlike in supervised FL, where each device is limited by its fixed local dataset, an agent in FRL can always collect new trajectories by itself, so that the gain over separate local training is faster convergence rather than higher accuracy.
Ideally, the number of samples that each agent needs to reach a target accuracy decreases as $1/K$ with $K$ agents, which is referred to as the \emph{linear speedup}.

\begin{table*}[t]
\caption{Comparison with related works.}
\label{tab:rel}
\centering\footnotesize\setlength{\tabcolsep}{3.5pt}
\adjustbox{width=1\linewidth}{
\begin{tabular}{@{}lccccccc@{}}
\toprule
Method & \makecell{Reinforcement\\learning} & \makecell{Second-order\\method} & \makecell{Linear\\aggregation} & \makecell{Uplink\\$\ll d$ symbols} & \makecell{No inversion\\after the channel} & \makecell{Noisy multiple-\\access channel} & \makecell{Linear speedup\\proven}\\
\midrule
Federated TD and Q-learning~\cite{khodadadian2022frl} & \cmark & \xmarkg & \cmark & \xmarkg & \cmark & \xmarkg & \cmark\\
EF-TD~\cite{mitra2024compressed} & \cmark & \xmarkg & \xmarkg & \cmark & \cmark & \xmarkg & \cmark\\
\makecell[l]{AirComp-FedTD~\cite{dalfabbro2025otatd}, AirComp-FedPG~\cite{yang2024otapg}} & \cmark & \xmarkg & \cmark & \xmarkg & \cmark & \cmark & \cmark\\
\midrule
FedNPG~\cite{yang2024fednpg} & \cmark & \cmark & \cmark & \xmarkg & \cmark & \xmarkg & \xmarkg\\
FedNPG with over-the-air CG & \cmark & \cmark & \cmark & \xmarkg & \xmarkg & \cmark & \xmarkg\\
FedNPG-ADMM~\cite{lan2023fednpgadmm} & \cmark & \cmark & \cmark & \xmarkg & \cmark & \xmarkg & \cmark\\
\midrule
DANE~\cite{shamir2014dane}, GIANT~\cite{wang2018giant} & \xmarkg & \cmark & \cmark & \xmarkg & \cmark & \xmarkg & --\\
Over-the-air second-order FL~\cite{yang2022over} & \xmarkg & \cmark & \cmark & \xmarkg & \cmark & \cmark & --\\
GP-FL~\cite{hamidi2024gpfl} & \xmarkg & \cmark & \cmark & \xmarkg & \xmarkg & \cmark & --\\
FedNL~\cite{safaryan2022fednl}, FedNS~\cite{li2024fedns} & \xmarkg & \cmark & \xmarkg & \xmarkg & \xmarkg & \xmarkg & --\\
\midrule
\textbf{\AirSNPG (Ours)} & \cmark & \cmark & \cmark & \cmark & \cmark & \cmark & \cmark\\
\bottomrule
\end{tabular}
}
\end{table*}

In FRL, the sample complexity of federated policy gradient (PG) was first shown to improve with the number of agents~\cite{fan2021fault}, and the linear speedup was then proven for federated temporal-difference (TD) learning and Q-learning under Markovian sampling~\cite{khodadadian2022frl}, for federated TD learning with compressed updates~\cite{mitra2024compressed} and over erasure channels~\cite{dalfabbro2023erasure}, and for asynchronous federated PG~\cite{lan2025afedpg}.
These methods are of first order, and the same change in the parameters may result in different amounts of change in the policy, which makes the learning slow.
Natural policy gradient (NPG)~\cite{kakade2001npg} and trust region policy optimization (TRPO)~\cite{schulman2015trpo} instead multiply the gradient by the inverse Fisher information matrix (FIM), which gives the steepest ascent direction with respect to the change in the policy rather than the change in the parameters.
This second-order update yields faster and more stable learning, and the best-known sample complexity for an $\varepsilon$-optimal policy improves from $\mathcal{O}(\varepsilon^{-3})$ for PG, up to logarithmic factors~\cite{yuan2022general}, to $\mathcal{O}(\varepsilon^{-2})$ for NPG~\cite{mondal2024improved}.

The linear speedup makes FRL more sample-efficient as the number of agents increases, whereas in wireless networks, a larger number of agents also increases the communication overhead.
Because the trajectories depend on the current policy, all agents have to upload their updates in every round, and with orthogonal multiple access, the required uplink resources grow linearly with the number of agents.
Over-the-air computation resolves this issue by letting all agents transmit simultaneously over the same resource, so that the multiple-access channel computes the sum of their signals~\cite{zhu2020baa,yang2020federated,8849334}.
For first-order FRL, the linear speedup is preserved over the air for federated TD learning~\cite{dalfabbro2025otatd} and PG~\cite{yang2024otapg}, with $d$ symbols per round for a policy with $d$ parameters.
A random sketch that all agents regenerate from a shared seed reduces the uplink further to $L\ll d$ symbols per round regardless of the number of agents, since the sum of the sketched vectors is the sketch of their sum~\cite{jang2024fedzoe,aircirc}.
However, this approach does not extend to second-order FRL, since the NPG direction, as the solution of a linear system with the global FIM, is not a sum of local quantities that the channel can compute, and its sketch is not the solution of the sketched system.

\subsection{Challenges and Related Works}

In federated NPG, the server needs the NPG direction $(\bF+\lambda\bI)^{-1}\bg$ with a damping factor $\lambda>0$, where the FIM $\bF$ and the gradient $\bg$ are averages over the agents before the multiplication.
Our goal is to obtain this direction from a single over-the-air transmission of $L\ll d$ symbols per round.

\paragraph*{C1) Nonlinearity of the NPG direction}
A known difficulty of federated second-order methods is that the inverse is not linear, \ie, the average of the local natural gradients, which is what the multiple-access channel provides, differs from the NPG direction.
With an uplink of $\mathcal{O}(d)$ per round, this difference can be corrected over the rounds, \eg, by the dual variables of FedNPG-ADMM~\cite{lan2023fednpgadmm}, and FedNPG~\cite{yang2024fednpg} and the second-order FL methods in~\cite{shamir2014dane,wang2018giant,yang2022over} also transmit at least $d$ symbols.
When the uplink is reduced to $L\ll d$ symbols by a sketch, however, a new difficulty arises, since the sketch of the inverse FIM is not the inverse of the sketched FIM.
Thus, a natural gradient that is sketched after the inversion is a Euclidean projection, which ignores the Fisher metric, and among the directions in the subspace of the sketch, it does not in general maximize the policy improvement within the Kullback--Leibler (KL) budget of NPG.
Randomized subspace Newton~\cite{gower2019rsn} avoids this difference in the centralized setting by solving the second-order step within the subspace, whereas the existing federated methods do not address it with a reduced uplink: GP-FL~\cite{hamidi2024gpfl} inverts the curvature after the channel, and FedNL~\cite{safaryan2022fednl} and FedNS~\cite{li2024fedns} rely on agent-specific compressors, whose outputs the channel cannot sum.

\paragraph*{C2) Uplink reduction for second-order updates}
Hessian-free conjugate gradient (CG)~\cite{martens2010hf}, which TRPO uses to compute the natural gradient~\cite{schulman2015trpo}, avoids forming $\bF$.
However, every CG iteration needs the product $\bF\bv$ of the global FIM and a vector $\bv$, as in distributed Newton-CG~\cite{zhang2015disco}.
With $\Icg$ CG iterations, federated NPG with over-the-air CG therefore transmits $(1+\Icg)d$ symbols in $1+\Icg$ sequential transmissions per round, and the noise of every received product propagates through the remaining iterations.
Similarly, the dual variables of FedNPG-ADMM accumulate the receiver noise over the rounds.
Newton sketch~\cite{pilanci2017newton} reduces the computation of a centralized second-order step and does not address the uplink.

\paragraph*{C3) Linear speedup of second-order FRL over the air}
For first-order FRL, the linear speedup over the air has already been established~\cite{dalfabbro2025otatd,yang2024otapg}, since the aggregate is linear in the local updates.
For federated NPG over the air, however, three effects may prevent the linear speedup.
First, the average of the local solutions retains the bias of the local inversion, which does not decrease with $K$, as in one-shot averaging~\cite{zhang2013communication}.
Second, at a fixed receive SNR, the noise power is proportional to the signal power and does not decrease with $K$ either.
Third, the sketch adds an error to the direction.
The existing analyses of federated NPG~\cite{yang2024fednpg,lan2023fednpgadmm} assume an exact uplink, and it has not been analyzed whether, and up to which number of agents, the linear speedup holds under these three effects.

In \cref{tab:rel}, we compare the proposed scheme with the closest prior studies.
Motivated by the above challenges, we identify the following research question:
\begin{mdframed}[outerlinecolor=black,outerlinewidth=1pt,linecolor=cccolor,middlelinewidth=0pt,roundcorner=0pt]
  \begin{center}
    \textbf{\textit{RQ: Can federated NPG be performed over the air with a single transmission of $L\ll d$ symbols per round, while retaining both the curvature information and the linear speedup of FRL?}}
  \end{center}
\end{mdframed}

\subsection{Approach and Contributions}

To address the research question, we propose \AirSNPG.
In every round, all nodes regenerate the same sketch from a shared seed, and each agent computes a sketched gradient with $L$ entries and an $L\times L$ sketched FIM from its own data, which define the NPG problem within the subspace spanned by the sketch.
Each agent solves this problem locally, and all agents transmit the $L$ coefficients of their solutions in one over-the-air transmission.
Since the inverse is applied before the channel, the receiver noise perturbs the final solution but not the inversion.
In a nutshell, our salient contributions are summarized as follows:
\begin{itemize}[leftmargin=*]
    \item \textbf{Sketched NPG with local solutions:} We formulate NPG in a shared random subspace as a federated least-squares problem, which each agent solves locally and transmits with $L\ll d$ symbols by a layer-wise Kronecker sketch. Since the FIM is sketched before the inversion, the solution maximizes the policy improvement within the KL budget among the directions in the subspace. In the experiments, \AirSNPG transmits $1.2$--$1.6\%$ of the policy parameters per round and attains the highest return among the baselines with the same uplink.
    \item \textbf{Receiver noise as a damping:} We prove that the receiver noise is equivalent to an additional damping of the local problem and derive the optimal damping in closed form, which each agent computes locally. In the experiments, this damping improves the return at low SNR, and \AirSNPG attains a higher return than the uncompressed baselines with the same transmit energy per round.
    \item \textbf{Linear speedup over a compressed and noisy uplink:} We prove that \AirSNPG attains the rate of centralized NPG up to the approximation and sketch errors and that every agent needs $\mathcal{O}(1/(K\varepsilon^{2}))$ samples with up to $K=\mathcal{O}(\varepsilon^{-1/2})$ agents. To the best of our knowledge, this is the first linear speedup guarantee for a second-order FRL method with a compressed uplink over a noisy channel. In the experiments, the number of rounds to reach a given return decreases with the number of agents.
\end{itemize}

\subsection{Notation}
Bold lowercase and uppercase letters denote vectors and matrices, respectively, and $[K]=\{1,\dots,K\}$.
$\bI_L$ is the $L\times L$ identity matrix, $\otimes$ is the Kronecker product, $\blkdiag(\cdot)$ is the block-diagonal matrix of its arguments, $\trace(\cdot)$ is the trace, and $\range(\cdot)$ is the column space.
$\norm{\cdot}$ is the Euclidean norm of a vector and the spectral norm of a matrix, $\norm{\cdot}_{\mathrm{F}}$ is the Frobenius norm, and $\norm{\bv}_{\bM}^2=\bv^\top\bM\bv$ for $\bM\succeq\b0$.

\section{Preliminaries: Natural Policy Gradient}\label{sec:background}

In this section, we briefly review the Markov decision process, the policy gradient, and the natural policy gradient.
Readers familiar with these concepts may skip this section and proceed to \cref{sec:model}.

\subsection{Markov Decision Process and Policy Optimization}

Consider a Markov decision process with a state space $\mathcal{S}$, an action space $\mathcal{A}$, a state transition probability $\mathcal{P}:\mathcal{S}\times\mathcal{A}\times\mathcal{S}\to\Rset$, a reward function $R:\mathcal{S}\times\mathcal{A}\to\Rset$, and a discount factor $\gamma\in(0,1)$~\cite{sutton2018rl}.
At every time step $j$, the agent observes the state $s_j\in\mathcal{S}$ (\eg, the joint angles and velocities of a robot), takes an action $a_j\in\mathcal{A}$ (\eg, its joint torques), receives the reward $R(s_j,a_j)$, and the environment transitions to the next state $s_{j+1}\sim\mathcal{P}(\cdot|s_j,a_j)$.
The agent chooses its actions by a policy $\pi_\btheta:\mathcal{S}\times\mathcal{A}\to\Rset$, where $\pi_\btheta(a|s)$ is the probability of the action $a$ in the state $s$ and is given by a neural network with parameters $\btheta\in\Rset^d$.
The resulting sequence $\tau=(s_0,a_0,s_1,a_1,\dots)$ is referred to as a trajectory, and $\tau\sim\pi_\btheta$ denotes a trajectory with $a_j\sim\pi_\btheta(\cdot|s_j)$ for all $j$, where $s_0$ is drawn from a given initial distribution.
The goal of policy optimization is to find the parameters that maximize the expected discounted return
\begin{equation}\label{eq:return}
    J(\btheta)=\E_{\tau\sim\pi_\btheta}\big[G(\tau)\big],\qquad G(\tau)=\sum_{j=0}^{\infty}\gamma^jR(s_j,a_j).
\end{equation}
Moreover, the advantage function $A^{\pi_\btheta}:\mathcal{S}\times\mathcal{A}\to\Rset$ is defined as
\begin{align}\label{eq:adv}
    A^{\pi_\btheta}(s,a)&=\E_{\tau\sim\pi_\btheta}\big[G(\tau)\,\big|\,s_0=s,a_0=a\big]\notag\\
    &\quad-\E_{\tau\sim\pi_\btheta}\big[G(\tau)\,\big|\,s_0=s\big],
\end{align}
which compares the action $a$ with the average action of the policy in the state $s$.

\subsection{Policy Gradient and Natural Policy Gradient}

\paragraph*{Policy gradient}
PG methods maximize \eqref{eq:return} by gradient ascent, \ie,
\begin{equation}\label{eq:pgupdate}
    \btheta\leftarrow\btheta+\eta\bg,
\end{equation}
with a step size $\eta>0$, where the PG $\bg$ is given by the policy gradient theorem~\cite{sutton1999pg} as
\begin{equation}\label{eq:pg}
    \bg=(1-\gamma)\nabla J(\btheta)=\E_{(s,a)\sim\nu_\btheta}\big[\bpsi_\btheta(s,a)A^{\pi_\btheta}(s,a)\big].
\end{equation}
Here, the constant factor $1-\gamma$ is absorbed into the step size, $\bpsi_\btheta(s,a)=\nabla_\btheta\log\pi_\btheta(a|s)$ is the score function, and $\nu_\btheta(s,a)=(1-\gamma)\sum_{j\ge0}\gamma^j\Pr(s_j=s,a_j=a)$ is the discounted visitation distribution of the state-action pairs along a trajectory $\tau\sim\pi_\btheta$.

\paragraph*{Natural policy gradient}
The PG update \eqref{eq:pgupdate} is the steepest ascent with respect to the Euclidean norm of $\btheta$ and thus depends on the parameterization, since a change of $\btheta$ of the same norm may change the policy considerably in some directions and slightly in others.
NPG~\cite{kakade2001npg} instead measures an update $\bDelta$ by the resulting change of the policy.
To the second order, the KL divergence between $\pi_\btheta(\cdot|s)$ and $\pi_{\btheta+\bDelta}(\cdot|s)$, averaged over the states visited by $\pi_\btheta$, is $\frac12\bDelta^\top\bF\bDelta$, where $\bF=\E_{(s,a)\sim\nu_\btheta}[\bpsi_\btheta(s,a)\bpsi_\btheta(s,a)^\top]$ is the FIM.
NPG maximizes the first-order improvement of $J$ within a KL budget $\delta>0$, \ie,
\begin{equation}\label{eq:npg}
    \max_{\bDelta\in\Rset^d}~\bg^\top\bDelta\quad\text{s.t.}\quad\tfrac12\bDelta^\top\bF_\lambda\bDelta\le\delta,
\end{equation}
where $\bF_\lambda=\bF+\lambda\bI_d$ with a damping factor $\lambda>0$.
The solution of \eqref{eq:npg} is given by
\begin{equation}\label{eq:npgstep}
    \bDelta=\beta\bw,\quad \bw=\bF_\lambda^{-1}\bg,\quad \beta=\sqrt{\frac{2\delta}{\bw^\top\bF_\lambda\bw}},
\end{equation}
where the KL-normalized step size $\beta$ satisfies the constraint with equality, so that the update is invariant to the scale of $\bg$.
Moreover, $\bw$ is the solution of the regularized least-squares regression of the advantage function on the score function, \ie, $\min_{\bw}\E_{\nu_\btheta}[(\bpsi_\btheta^\top\bw-A^{\pi_\btheta})^2]+\lambda\norm{\bw}^2$~\cite{kakade2001npg,agarwal2021pg}, which we use in \cref{sec:formulation}.

\begin{figure*}[t]
\centering
\includegraphics[width=1\linewidth]{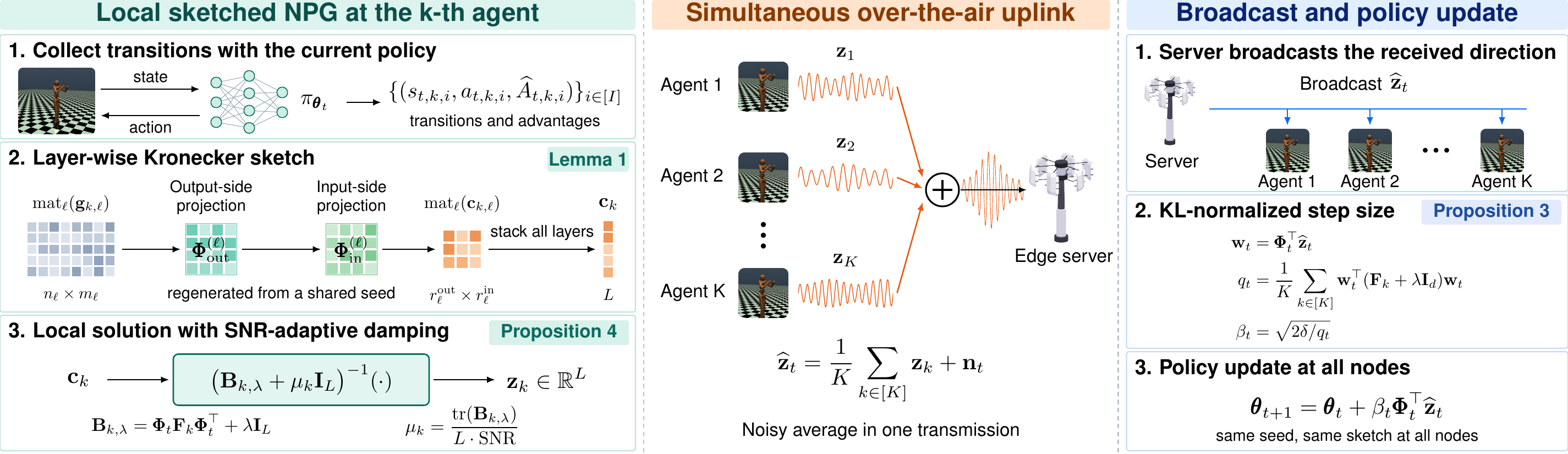}
\caption{Schematic diagram of one round of \AirSNPG.}
\label{fig:overview}
\end{figure*}

\section{System Model}\label{sec:model}

We consider a wireless network in which an edge server, acting as a parameter server, and $K$ agents indexed by $k\in[K]$ train a common policy $\pi_\btheta$.
Each agent interacts with its own instance of the same environment, \ie, all agents have the same state and action spaces and the same state transition probability.
In every round $t$, each agent collects trajectories with the current policy and transmits its local update over a shared wireless uplink.
The server then updates the policy and broadcasts it to the agents.

\paragraph*{Channel model}
In this paper, we focus on the design of the transmitted symbols for federated NPG and on the effect of the receiver noise on its convergence, rather than on beamforming, and thus consider an additive white Gaussian noise (AWGN) multiple-access channel.
When the agents transmit blocks of $L$ real symbols $\bx_{t,k}\in\Rset^L$ simultaneously, the server receives
\begin{equation}\label{eq:mac}
    \widetilde\by_t=\sum_{k\in[K]}\bx_{t,k}+\widetilde\bn_t,\qquad \norm{\bx_{t,k}}^2\le LP,
\end{equation}
where $\widetilde\bn_t$ has i.i.d. $\mathcal{N}(0,N_0)$ entries and $P$ is the power budget per symbol.
Over fading channels, the received signal is reduced to \eqref{eq:mac} by channel inversion at the agents~\cite{zhu2020baa} or by uniform-forcing receive beamforming at a multi-antenna server~\cite{yang2020federated,jang2024fedzoe}, as in the previous studies, and the effect of channel estimation errors can be mitigated as in~\cite{11494188}.

\paragraph*{Over-the-air aggregation}
Agent $k$ transmits its local symbols $\bu_{t,k}\in\Rset^L$, which are defined below, as $\bx_{t,k}=\sqrt{\rho_t}\bu_{t,k}$ with a common scaling factor $\rho_t$.
To satisfy the power budgets in \eqref{eq:mac}, the scaling factor is determined by the symbol norms of the round, as in~\cite{jang2024fedzoe},
\begin{equation}\label{eq:power}
    \rho_t=\min_{k\in[K]}\frac{LP}{\norm{\bu_{t,k}}^2},
\end{equation}
which the server computes from the scalars $\norm{\bu_{t,k}}^2$ that the agents report digitally.
The server divides the received signal $\widetilde\by_t=\sqrt{\rho_t}\sum_{k\in[K]}\bu_{t,k}+\widetilde\bn_t$ by $K\sqrt{\rho_t}$, which gives the noisy average
\begin{equation}\label{eq:rx}
    \by_t=\frac{1}{K}\sum_{k\in[K]}\bu_{t,k}+\bn_t,
\end{equation}
where $\quad\bn_t\sim\mathcal{N}\big(\b0,\sigma_t^2\bI_L\big)$ and $\quad\sigma_t^2=\frac{N_0}{K^2\rho_t}$.
The receive SNR of the aggregate is defined as $\SNR=\norm{\frac{1}{K}\sum_{k\in[K]}\bu_{t,k}}^2/(L\sigma_t^2)$.
Since $\rho_t$ in \eqref{eq:power} is inversely proportional to the energy of the symbols, the receive SNR does not change when all $\bu_{t,k}$ are scaled by a common factor.
Moreover, the noise power is given by
\begin{equation}\label{eq:noisepow}
    L\sigma_t^2=\frac{N_0\max_{k\in[K]}\norm{\bu_{t,k}}^2}{K^2P},
\end{equation}
which decreases with the square of the number of agents because their signals add coherently.
As in~\cite{yang2022over,jang2024fedzoe}, we assume that the downlink is a reliable digital broadcast.

\paragraph*{Local symbols}
In round $t$, agent $k$ collects $I$ transitions $\{(s_{t,k,i},a_{t,k,i})\}_{i\in[I]}$ with the current policy $\pi_{\btheta_t}$, estimates the advantages $\widehat A_{t,k,i}$ with a local critic, and computes the local PG and the local FIM as
\begin{equation}\label{eq:localstat}
    \bg_{t,k}=\frac1I\sum_{i\in[I]}\bpsi_{t,k,i}\widehat A_{t,k,i},\quad \bF_{t,k}=\frac1I\sum_{i\in[I]}\bpsi_{t,k,i}\bpsi_{t,k,i}^\top,
\end{equation}
where $\bpsi_{t,k,i}=\bpsi_{\btheta_t}(s_{t,k,i},a_{t,k,i})$.
In every round, the goal is to compute the NPG step \eqref{eq:npgstep} with the PG and the FIM averaged over the agents.
Federated PG transmits $\bu_{t,k}=\bg_{t,k}$ with $L=d$, whereas in \AirSNPG, every agent transmits the $L$ coefficients of its local NPG direction in a shared subspace, as described in \cref{sec:scheme}.

\section{Proposed Scheme: \AirSNPG}\label{sec:scheme}

In this section, we present \AirSNPG, which determines the local symbols $\bu_{t,k}$ in \eqref{eq:rx} by i) a layer-wise Kronecker sketch that defines a shared random subspace, ii) a federated least-squares formulation of the NPG problem in this subspace, and iii) a local solution at every agent, whose $L$ coefficients are transmitted as $\bu_{t,k}$.
Figure \ref{fig:overview} depicts one round of \AirSNPG.
Since this section describes one round, we omit the round index $t$ of the local quantities for brevity of the notation, \eg, $\bg_k=\bg_{t,k}$ and $\bF_k=\bF_{t,k}$, and denote the global PG and FIM by $\bg=\frac1K\sum_{k\in[K]}\bg_k$ and $\bF=\frac1K\sum_{k\in[K]}\bF_k$.

\subsection{Layer-Wise Kronecker Sketch}\label{sec:kron}

A sketch $\bPhi_t\in\Rset^{L\times d}$ is called orthonormal if $\bPhi_t\bPhi_t^\top=\bI_L$. In this case, $\bPhi_t^\top\bPhi_t$ is the orthogonal projector onto $\range(\bPhi_t^\top)$, and $\norm{\bPhi_t^\top\bv}=\norm{\bv}$ for every $\bv\in\Rset^L$.
A sketch generated from a seed known to all nodes requires no communication, and since the sum of the sketched vectors is the sketch of their sum, sketching commutes with over-the-air aggregation.

\paragraph*{Structure of the score}
Let layer $\ell\in[\NL]$ of the policy network map $m_\ell$ inputs, the last of which is a constant one for the bias, to $n_\ell$ outputs with the weight matrix $\bW_\ell\in\Rset^{n_\ell\times m_\ell}$, and let $\btheta_\ell=\vecop(\bW_\ell)\in\Rset^{d_\ell}$ with $d_\ell=n_\ell m_\ell$, where $\vecop(\cdot)$ stacks the columns of a matrix into a vector.
For a sample $(s,a)$, let $\balpha_\ell\in\Rset^{m_\ell}$ be the input of layer $\ell$, and let $\bzeta_\ell\in\Rset^{n_\ell}$ be the derivative of $\log\pi_\btheta(a|s)$ with respect to the pre-activation $\bW_\ell\balpha_\ell$, which backpropagation provides.
By the chain rule, the score block of layer $\ell$ is the outer product
\begin{equation}\label{eq:scoreouter}
    \bpsi_\ell=\vecop\big(\bzeta_\ell\balpha_\ell^\top\big)=\balpha_\ell\otimes\bzeta_\ell\in\Rset^{d_\ell}.
\end{equation}
Hence, the layer blocks of the gradient and every Fisher-vector product are $n_\ell\times m_\ell$ matrices, motivating a sketch that compresses the input and output sides of each layer separately.

\paragraph*{Kronecker sketch}
In round $t$, all nodes generate two matrices per layer from the shared seed, namely $\Pin\in\Rset^{\rin\times m_\ell}$ and $\Pout\in\Rset^{\rout\times n_\ell}$, where $\rin=\min\{r,m_\ell\}$ and $\rout=\min\{r,n_\ell\}$ for a rank parameter $r$.
Each matrix consists of the first rows of a Haar-distributed orthogonal matrix, \ie, an orthogonal matrix drawn uniformly at random, and thus has orthonormal rows.
It is obtained by the QR decomposition of a matrix with i.i.d. standard Gaussian entries~\cite{mezzadri2007haar} at a cost of $\mathcal{O}\big(m_\ell(\rin)^2+n_\ell(\rout)^2\big)$ operations per layer, which is negligible compared with the Fisher-vector products.
With these matrices, the sketch is defined as
\begin{align}\label{eq:kron}
    \bPhi^{(\ell)}&=\Pin\otimes\Pout\in\Rset^{L_\ell\times d_\ell},\notag\\
    \bPhi_t&=\blkdiag\big(\bPhi^{(1)},\dots,\bPhi^{(\NL)}\big)\in\Rset^{L\times d},
\end{align}
where $L_\ell=\rin\rout$ and $L=\sum_{\ell\in[\NL]}L_\ell$.
The following lemma summarizes the properties of \eqref{eq:kron} that are used by \AirSNPG, where $\matop_\ell(\cdot)$ denotes the inverse of $\vecop(\cdot)$ with the matrix shape of layer $\ell$ or of its sketch.

\begin{lemma}[Kronecker sketch]\label{lem:kron}
    For every layer $\ell$, every $\bY\in\Rset^{n_\ell\times m_\ell}$, and every $\bZ\in\Rset^{\rout\times\rin}$, the sketch \eqref{eq:kron} satisfies the following properties:
    \begin{enumerate}[label=(\alph*),leftmargin=*]
        \item\label{kron:orth} \emph{Orthonormality:} $\bPhi^{(\ell)}\bPhi^{(\ell)\top}=\bI_{L_\ell}$, and hence $\bPhi_t\bPhi_t^\top=\bI_L$.
        \item\label{kron:enc} \emph{Encoding:} $\bPhi^{(\ell)}\vecop(\bY)=\vecop\big(\Pout\bY\Pin{}^{\top}\big)$.
        \item\label{kron:dec} \emph{Decoding:} $\bPhi^{(\ell)\top}\vecop(\bZ)=\vecop\big(\Pout{}^{\top}\bZ\Pin\big)$, whose matrix form has rank at most $\min\{\rin,\rout\}$.
        \item\label{kron:score} \emph{Sketched score:} $\bPhi^{(\ell)}\bpsi_\ell=(\Pin\balpha_\ell)\otimes(\Pout\bzeta_\ell)$, \ie, $\matop_\ell(\bPhi^{(\ell)}\bpsi_\ell)=(\Pout\bzeta_\ell)(\Pin\balpha_\ell)^\top$.
    \end{enumerate}
    \begin{IEEEproof}\normalfont
    By the mixed-product property $(\bM_1\otimes\bM_2)(\bM_3\otimes\bM_4)=(\bM_1\bM_3)\otimes(\bM_2\bM_4)$, we have $\bPhi^{(\ell)}\bPhi^{(\ell)\top}=(\Pin\Pin{}^\top)\otimes(\Pout\Pout{}^\top)=\bI_{\rin}\otimes\bI_{\rout}=\bI_{L_\ell}$, and the block-diagonal structure of $\bPhi_t$ gives \ref{kron:orth}.
    Properties \ref{kron:enc} and \ref{kron:dec} follow from the identity $\vecop(\bM_1\bY\bM_2)=(\bM_2^\top\otimes\bM_1)\vecop(\bY)$, and the rank bound holds since $\Pout{}^{\top}\bZ\Pin$ is a product with an $\rout\times\rin$ factor.
    Property \ref{kron:score} follows from \eqref{eq:scoreouter} and the mixed-product property.
    \end{IEEEproof}
\end{lemma}

\begin{figure}[t]
\centering
\includegraphics[width=\columnwidth]{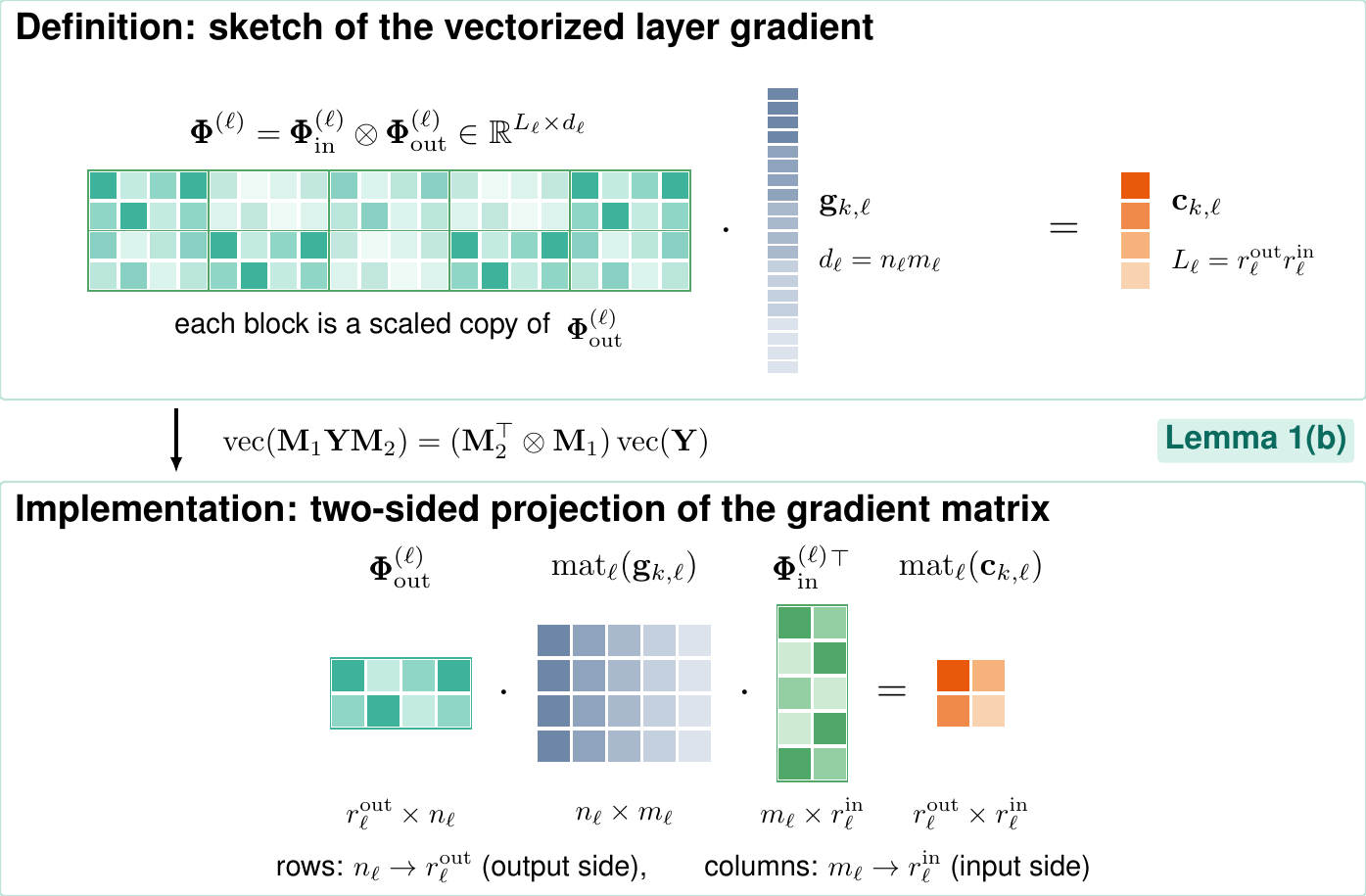}
\caption{Kronecker sketch of layer $\ell$ at agent $k$, which is applied to the matrix form of the layer gradient from both sides without forming $\bPhi^{(\ell)}$.}
\label{fig:kron}
\end{figure}

As depicted in \cref{fig:kron}, the sketch acts on the gradient matrix of every layer from both sides by \cref{lem:kron}\ref{kron:enc}.
Moreover, the range of $\bPhi^{(\ell)\top}$ consists of the low-rank matrices $\Pout{}^{\top}\bZ\Pin$, \ie, every coordinate of the sketch pairs a combination of the inputs of a layer with a combination of its outputs, which matches the outer-product structure \eqref{eq:scoreouter} of the score.
By \cref{lem:kron}\ref{kron:score}, the sketched gradient of every layer is computed from the projected inputs and backpropagated signals as
\begin{equation}\label{eq:ck}
    \bc_{k,\ell}\!=\!\bPhi^{(\ell)}\bg_{k,\ell}\!=\!\frac1I\!\sum_{i\in[I]}\!\widehat A_{k,i}\big(\Pin\balpha_{k,i,\ell}\big)\!\otimes\!\big(\Pout\bzeta_{k,i,\ell}\big),
\end{equation}
without forming the $d$-dimensional gradient.
Similarly, a sketched Fisher-vector product $\bPhi_t\bF_k\bPhi_t^\top\bv$ with a vector $\bv\in\Rset^L$ is computed by lifting $\bv$ with \cref{lem:kron}\ref{kron:dec}, applying one Fisher-vector product, and projecting the result back with \cref{lem:kron}\ref{kron:enc}, which requires only two small matrix products per layer.
Unlike a generic sketch of the flattened parameter vector, the Kronecker sketch assigns separate coordinates to every layer and is generated from $\sum_{\ell}\big(\rin m_\ell+\rout n_\ell\big)$ random numbers instead of $dL$.
% By aggregating $\bc_{k,\ell}, \ell\in[N_L]$, local update $\bg_k$ is sketched by 
% \begin{equation}
    % \bc_k = \bPhi_t \bg_k.
% \end{equation}
\cref{lem:kron} also holds for a layer with shared weights, \eg, a convolutional layer, where the score block is a sum of the outer products \eqref{eq:scoreouter} and \cref{lem:kron}\ref{kron:score} applies to every term.

\subsection{Problem Formulation: NPG in a Shared Random Subspace}\label{sec:formulation}

Before presenting the local problem that every agent solves, we specify the direction that a round of \AirSNPG aims to compute.
With the sketch \eqref{eq:kron}, the $L$ symbols of a round carry the coordinates $\bz\in\Rset^L$ of one direction $\bw=\bPhi_t^\top\bz$ in $\range(\bPhi_t^\top)$.
Since the goal of a round is the NPG step \eqref{eq:npgstep}, we restrict the NPG problem \eqref{eq:npg} to this subspace, rather than sketching the PG or the NPG direction of the parameter space.
Substituting $\bDelta=\bPhi_t^\top\bz$ into \eqref{eq:npg}, we have $\bg^\top\bPhi_t^\top\bz=\bc^\top\bz$ and, by \cref{lem:kron}\ref{kron:orth}, $\bz^\top\bPhi_t\bF_\lambda\bPhi_t^\top\bz=\bz^\top(\bB+\lambda\bI_L)\bz$, where
\begin{equation}\label{eq:cB}
    \bc=\bPhi_t\bg\in\Rset^L,\qquad \bB=\bPhi_t\bF\bPhi_t^\top\in\Rset^{L\times L}
\end{equation}
are the sketched gradient and the sketched FIM, respectively.
Hence, the NPG problem restricted to the sketch is given by
\begin{problem}\label{eq:snpg}
    \begin{alignat}{3}
        \text{\ref{eq:snpg}: } & & \max_{\bz\in\Rset^L} ~~ & \bc^\top\bz\quad\text{s.t.}\quad\tfrac12\bz^\top\bB_\lambda\bz\le\delta, \tag{\ref{eq:snpg}} &
    \end{alignat}
\end{problem}
where $\bB_\lambda=\bB+\lambda\bI_L$, so that the data enter only through $\bc$ and $\bB$.
To compare directions, we measure a direction $\bw$ by its first-order improvement $\beta\,\bg^\top\bw/(1-\gamma)$ under the KL-normalized step \eqref{eq:npgstep}, where
\begin{equation}\label{eq:Gamma}
    \beta\,\bg^\top\bw=\sqrt{2\delta}\,\Gamma(\bw),\qquad \Gamma(\bw)=\frac{\bg^\top\bw}{\sqrt{\bw^\top\bF_\lambda\bw}},
\end{equation}
which the full NPG direction maximizes with $\Gamma(\bF_\lambda^{-1}\bg)^2=\bg^\top\bF_\lambda^{-1}\bg$.

\begin{proposition}[Sketched NPG]\label{prop:sketchnpg}
    The solution of \ref{eq:snpg} is $\beta\bz^\star$ with
    \begin{equation}\label{eq:zstar}
        \bz^\star=\bB_\lambda^{-1}\bc,\qquad \beta=\sqrt{\frac{2\delta}{\bz^{\star\top}\bB_\lambda\bz^\star}},
    \end{equation}
    and $\beta\bPhi_t^\top\bz^\star$ maximizes $\bg^\top\bw$ over $\bw\in\range(\bPhi_t^\top)$ subject to $\frac12\bw^\top\bF_\lambda\bw\le\delta$, with $\Gamma(\bPhi_t^\top\bz^\star)^2=\bc^\top\bB_\lambda^{-1}\bc$.
    The proof can be found in Appendix~\ref{app:sketchnpg}.
\end{proposition}

\begin{figure}[t]
\centering
\definecolor{dfT}{HTML}{0B6B5F}\definecolor{dfTl}{HTML}{D8F1EA}\definecolor{dfTm}{HTML}{BFE3DA}
\definecolor{dfW}{HTML}{E8590C}\definecolor{dfWl}{HTML}{FFE8D6}\definecolor{dfWd}{HTML}{A04A00}
\definecolor{dfB}{HTML}{1F4E9E}\definecolor{dfBl}{HTML}{E1EAFE}
\definecolor{dfBg}{HTML}{E6EFFA}\definecolor{dfLn}{HTML}{AEBBC6}\definecolor{dfSh}{HTML}{D5DADF}
\begin{tikzpicture}[scale=1.12, font=\sffamily\scriptsize, >={Latex[length=1.9mm,width=1.5mm]},
  tagbox/.style={rounded corners=1.2pt, inner xsep=2.5pt, inner ysep=1.8pt, align=left}]
% example with d=3 and L=2 in the coordinates of the subspace
\begin{scope}
\clip[rounded corners=3pt] (-2.32,-1.38) rectangle (4.22,2.10);
% background: c^T z increases towards the upper side
\shade[top color=dfBg, bottom color=white, shading angle=-12.5] (-2.5,-1.5) rectangle (4.4,2.2);
% level lines of c^T z
\foreach \t in {-0.4897,0,0.4897,0.9793,1.9586}{
  \draw[dfLn, line width=0.3pt] ({\t*0.2169-3.2*0.9762},{\t*0.9762+3.2*0.2169}) -- ({\t*0.2169+5.2*0.9762},{\t*0.9762-5.2*0.2169});
}
% KL budget of the sketched NPG problem, with a soft shadow
\fill[dfSh, rotate=20, shift={(0.045,-0.075)}] (0,0) ellipse [x radius=2.236, y radius=1];
\shade[inner color=white, outer color=dfTm, rotate=20] (0,0) ellipse [x radius=2.236, y radius=1];
\draw[dfT, line width=0.7pt, rotate=20] (0,0) ellipse [x radius=2.236, y radius=1];
% level line through the solution (tangent to the ellipse)
\draw[dfT, line width=0.5pt, densely dashed] ({1.469*0.2169-3.2*0.9762},{1.469*0.9762+3.2*0.2169}) -- ({1.469*0.2169+5.2*0.9762},{1.469*0.9762-5.2*0.2169});
\end{scope}
\draw[dfLn, line width=0.5pt, rounded corners=3pt] (-2.32,-1.38) rectangle (4.22,2.10);
% direction of increasing c^T z
\draw[->, line width=0.6pt] (-2.05,0.42) -- (-1.877,1.20);
\node[anchor=west, inner sep=1.5pt] at (-1.97,0.74) {larger $\bc^\top\bz$};
\node[anchor=north west, inner sep=1.5pt, text=dfT] at (1.22,-0.60) {KL budget $\tfrac12\bz^\top\bB_\lambda\bz=\delta$};
% directions, each scaled to the KL budget
\draw[->, line width=1.1pt, dfB, dash pattern=on 3pt off 1.4pt on 0.8pt off 1.4pt] (0,0) -- (0.247,1.113);
\draw[->, line width=1.1pt, dfW, dash pattern=on 3.2pt off 1.6pt] (0,0) -- (2.128,0.629);
\draw[->, line width=1.4pt, dfT] (0,0) -- (1.524,1.166);
\fill[black] (0,0) circle (1.3pt);
\fill[dfT] (1.524,1.166) circle (1.5pt);
\node[tagbox, fill=dfTl, text=dfT, anchor=south west] at (1.64,1.28) {\textbf{sketched NPG (Ours)} \\$\bB_\lambda^{-1}\bc$};
\node[tagbox, fill=dfWl, text=dfWd, anchor=west] at (2.26,0.42) {\textbf{sketch of the}\\\textbf{NPG direction}\\$\bPhi_t\bF_\lambda^{-1}\bg$ };
\node[tagbox, fill=dfBl, text=dfB, anchor=south east] at (0.16,1.36) {\textbf{sketched PG} $\bc$};
\end{tikzpicture}
\caption{Example of the directions in the coordinates $\bz$ of the subspace for $d=3$ and $L=2$, where every direction is scaled to the KL budget of \ref{eq:snpg}.}
\label{fig:directions}
\end{figure}
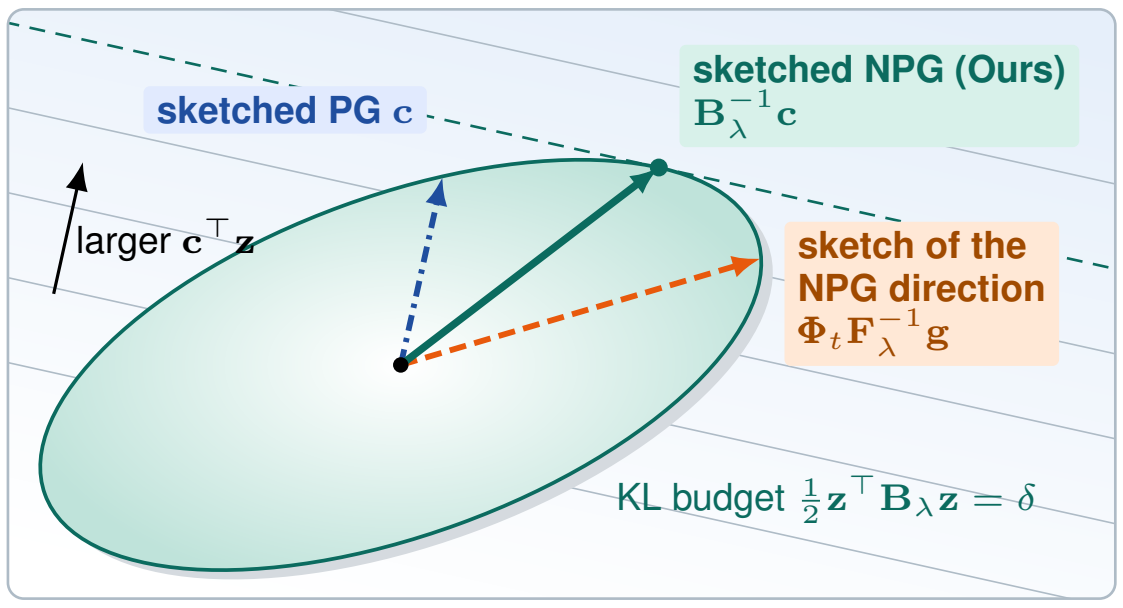

By \cref{prop:sketchnpg}, $\bPhi_t^\top\bz^\star$ is the $\bF_\lambda$-orthogonal projection of the NPG direction $\bF_\lambda^{-1}\bg$ onto $\range(\bPhi_t^\top)$, whereas sketching the solved direction gives its Euclidean projection, which lies in the same subspace and thus cannot have a larger $\Gamma$.
Likewise, $\bPhi_t^\top\bz^\star$ is at least as good as the sketched PG direction $\bPhi_t^\top\bPhi_t\bg$ with the same $L$ symbols.
In \cref{fig:directions}, we depict these directions for an example with $d=3$ and $L=2$.

\paragraph*{Federated least-squares form}
Since $\bc$ and $\bB$ are averages over the agents, $\bz^\star$ is a nonlinear function of the local PGs and FIMs, which the channel cannot compute.
To obtain a problem that the agents can solve separately, we write \ref{eq:snpg} in its least-squares form.
With the sketched score $\bphi_{k,i}=\bPhi_t\bpsi_{k,i}$, we define the local loss of agent $k$ as the damped least-squares fit of its advantages with the sketched score features,
\begin{equation}\label{eq:localloss}
    f_k(\bz)=\frac1I\sum_{i\in[I]}\big(\bz^\top\bphi_{k,i}-\widehat A_{k,i}\big)^2+\lambda\norm{\bz}^2.
\end{equation}
Expanding the square with \eqref{eq:localstat}, we rewrite \eqref{eq:localloss} by 
\begin{equation}\label{eq:lossquad}
    f_k(\bz)=\bz^\top\bB_{k,\lambda}\bz-2\bc_k^\top\bz+\frac1I\sum_{i\in[I]}\widehat A_{k,i}^2,
\end{equation}
where $\bc_k=\bPhi_t\bg_k$ and $\bB_{k,\lambda}=\bPhi_t\bF_k\bPhi_t^\top+\lambda\bI_L$ are the local counterparts of \eqref{eq:cB}.
Averaging \eqref{eq:lossquad} over the agents gives a quadratic function with the Hessian $2\bB_\lambda$ and the linear term $-2\bc^\top\bz$, whose minimizer is $\bz^\star$ of \eqref{eq:zstar}.
Hence, up to the scale $\beta$, \ref{eq:snpg} is equivalent to the federated least-squares problem
\begin{problem}\label{eq:global}
    \begin{alignat}{3}
        \text{\ref{eq:global}: } & & \min_{\bz\in\Rset^L} ~~ & \frac1K\sum_{k\in[K]}f_k(\bz), \tag{\ref{eq:global}} &
    \end{alignat}
\end{problem}
We denote its solution by $\zcen=\bB_\lambda^{-1}\bc$, which a server holding all $KI$ transitions would compute.
Solving \ref{eq:global} over the air, however, requires either the aggregation of $\bB$, \ie, $L(L+1)/2$ symbols, or an iterative over-the-air solver, which again incurs the sequential transmissions and the accumulation of the receiver noise.

\subsection{Local Problem and Its Solution}\label{sec:local}

In \AirSNPG, every agent instead solves its own term of \ref{eq:global}.
An additional damping $\mu_k\ge0$, which accounts for the receiver noise and is derived in \cref{sec:damping}, is included, so that the local problem is given by
\begin{problem}\label{eq:local}
    \begin{alignat}{3}
        \text{\ref{eq:local}: } & & \min_{\bz\in\Rset^L} ~~ & f_k(\bz)+\mu_k\norm{\bz}^2. \tag{\ref{eq:local}} &
    \end{alignat}
\end{problem}
Since $\bF_k\succeq\b0$ and $\lambda>0$, \ref{eq:local} is strictly convex by \eqref{eq:lossquad}, and setting its gradient to zero gives the local solution
\begin{equation}\label{eq:zk}
    \bz_k=\big(\bPhi_t\bF_k\bPhi_t^\top+(\lambda+\mu_k)\bI_L\big)^{-1}\bPhi_t\bg_k,
\end{equation}
which is, by \cref{prop:sketchnpg} applied to the local PG and FIM of agent $k$, the direction of the local sketched NPG problem with the damping $\lambda+\mu_k$.
Each agent computes \eqref{eq:zk} by $\Icg$ CG iterations, each of which needs one sketched Fisher-vector product, without forming $\bB_{k,\lambda}$.
The computation at an agent is therefore comparable to that of a TRPO step.

\paragraph*{Error of averaging local solutions}
Let $\bar\bz=\frac1K\sum_{k\in[K]}\bz_k$ with $\mu_k=0$, and let $\bD_k=\bB_{k,\lambda}-\bB_\lambda$, which sum to zero over the agents.
The identity $\bB_{k,\lambda}^{-1}=\bB_\lambda^{-1}-\bB_\lambda^{-1}\bD_k\bB_{k,\lambda}^{-1}$ gives $\bz_k=\bB_\lambda^{-1}\bc_k-\bB_\lambda^{-1}\bD_k\bz_k$, and averaging over the agents, we have
\begin{equation}\label{eq:avgerr}
    \bar\bz-\zcen=-\bB_\lambda^{-1}\frac1K\sum_{k\in[K]}\bD_k\big(\bz_k-\bar\bz\big),
\end{equation}
where $\zcen=\bB_\lambda^{-1}\bc$ denotes the solution of \ref{eq:global}.
The quantity $\bar\bz-\zcen$ represents the covariance across the agents between the deviation of the curvature and that of the solution.
This error vanishes if all agents have the same FIM.
For identical environments, both deviations are sampling errors, so that the error is of order $1/I$, and its leading term is proportional to the residual of the least-squares fit (\cref{lem:sampling} in Appendix~\ref{app:conv}).
Aggregating the curvature before the inversion would remove this error, but the inverse would then act on a noisy aggregate, so that the receiver noise biases the direction.

\subsection{Over-the-Air Aggregation and KL-Normalized Step}

The local symbols of \AirSNPG are the local solutions, \ie, $\bu_{t,k}=\bz_k$, and by \eqref{eq:rx}, the server receives
\begin{equation}\label{eq:rxz}
    \widehat\bz_t=\frac{1}{K}\sum_{k\in[K]}\bz_k+\bn_t
\end{equation}
in one transmission of $L$ symbols.
The server broadcasts $\widehat\bz_t$, and every node forms the direction $\bw_t=\bPhi_t^\top\widehat\bz_t$.
Each agent then computes the scalar $q_{t,k}=\bw_t^\top(\bF_k+\lambda\bI_d)\bw_t$ with one Fisher-vector product, and the scalars are aggregated into $q_t=\frac{1}{K}\sum_{k\in[K]}q_{t,k}$.
Finally, all nodes update the policy by $\btheta_{t+1}=\btheta_t+\beta_t\bw_t$ with $\beta_t=\sqrt{2\delta/q_t}$ as in \eqref{eq:npgstep}.
% As $\beta_t$ is computed from the received direction, every step satisfies the KL budget (\cref{prop:noise}), which requires one extra uplink symbol per round.
The overall procedure of a round is summarized in \cref{alg:round}.

% , where $\trace(\bB_{k,\lambda})$ is estimated by the Hutchinson method, which averages $\bv^\top\bB_{k,\lambda}\bv$ over a few random vectors $\bv$.

\begin{algorithm}[t]
\caption{\AirSNPG (round $t$). }
\small
\label{alg:round}
\KwIn{policy $\btheta_t$, KL budget $\delta$, damping $\lambda$, rank parameter $r$, number of CG iterations $\Icg$, target receive SNR}
\KwOut{policy $\btheta_{t+1}$}
{\underline{\textsc{On all nodes:}} generate the Kronecker factors $\{\Pin,\Pout\}_{\ell\in[\NL]}$ from the shared seed of round $t$}\;
\underline{\textsc{On agents (in parallel):}}\;
\Indp
Collect $I$ transitions with $\pi_{\btheta_t}$\;
Estimate the advantages $\widehat A_{k,i}$\;
Compute $\bc_k$ by \eqref{eq:ck} \;
Compute $\mu_k$ by \eqref{eq:mustar} with Hutchinson probes of $\trace(\bB_{k,\lambda})$\;
Solve \eqref{eq:zk} locally by $\Icg$ CG iterations\;
Transmit $\bu_{t,k}=\bz_k$ \;
\Indm
\underline{\textsc{On server:}} receive $\widehat\bz_t$ by \eqref{eq:rxz} and broadcast it\;
\underline{\textsc{On agents:}} $\bw_t\leftarrow\bPhi_t^\top\widehat\bz_t$; transmit $q_{t,k}=\bw_t^\top(\bF_k+\lambda\bI_d)\bw_t$ \;
\underline{\textsc{On server:}} compute $\beta_t=\sqrt{2\delta/q_t}$ and broadcast it\;
\underline{\textsc{On all nodes:}} $\btheta_{t+1}\leftarrow\btheta_t+\beta_t\bw_t$\;
\end{algorithm}

\section{Theoretical Analysis}\label{sec:analysis}

In this section, we theoretically analyze i) the effect of the receiver noise on the direction, ii) the optimal damping, and iii) the convergence of \AirSNPG and its linear speedup in the number of agents.
For brevity, unless stated otherwise, $\bF$ and $\bg$ are the global quantities of the round, and $\bPhi=\bPhi_t$.

\subsection{Receiver Noise in the Direction}

\begin{proposition}[Noise in the direction]\label{prop:noise}
    Let $\widehat\bz=\bar\bz+\bn$. Then, $\norm{\bPhi^\top\widehat\bz-\bPhi^\top\bar\bz}=\norm{\bn}$, \ie, the receiver noise is mapped onto the direction without amplification. Moreover, if the scalar $q_t=\bw_t^\top\bF_\lambda\bw_t$ is received without error, then every step satisfies $\frac12\beta_t^2\bw_t^\top\bF_\lambda\bw_t=\delta$ regardless of the noise in $\bw_t$, and if it is received as $q_t(1+\epsilon)$ with $|\epsilon|<1$, then $\frac12\beta_t^2\bw_t^\top\bF_\lambda\bw_t\le\delta/(1-|\epsilon|)$.
\begin{IEEEproof}\normalfont
    Since $\bPhi\bPhi^\top=\bI_L$, we have $\norm{\bPhi^\top\bn}=\norm{\bn}$.
    Since $\beta_t$ is computed from the received direction $\bw_t$, which all nodes know, a scalar received as $q_t(1+\epsilon)$ gives $\frac12\beta_t^2\bw_t^\top\bF_\lambda\bw_t=\delta/(1+\epsilon)$, which equals $\delta$ for $\epsilon=0$ and is at most $\delta/(1-|\epsilon|)$ otherwise.
\end{IEEEproof}
\end{proposition}

\cref{prop:noise} shows that the receiver noise changes the direction of the step but not its KL divergence, whereas in FedNPG with over-the-air CG, it propagates through the CG recursion.
The scalar $q_t$ can be transmitted repeatedly at a negligible uplink cost.

\subsection{SNR-Adaptive Damping}\label{sec:damping}

Since the signal and noise components of the direction share the KL budget, the noise reduces the step along the signal component.
In this subsection, we show that this loss is equivalent to an additional damping.
Suppose that the agents add $\mu\ge0$ to the damping of \eqref{eq:zk}, \ie, $\bz_k(\mu)=(\bB_{k,\lambda}+\mu\bI_L)^{-1}\bc_k$.
By \eqref{eq:rx}, the server receives $\widehat\bz=\bar\bz(\mu)+\bn$, where $\bn$ has zero mean and covariance $\sigma^2\bI_L$ with $\sigma^2=\norm{\bar\bz(\mu)}^2/(L\cdot\SNR)$.
That is, the noise power is proportional to the power of the transmitted signal.
With $\bw=\bPhi^\top\widehat\bz$, we measure the quality of the noisy direction by
\begin{equation}\label{eq:gammabar}
    \bar\Gamma(\mu)^2=\frac{\big(\E[\bc^\top\widehat\bz]\big)^2}{\E\big[\widehat\bz^\top\bB_\lambda\widehat\bz\big]},
\end{equation}
which is the counterpart of $\Gamma^2$ in \eqref{eq:Gamma}, since $\widehat\bz^\top\bB_\lambda\widehat\bz$ concentrates around its mean when the effective rank of $\bB_\lambda$ is large.
The damping is then designed by solving the following problem:
\begin{problem}\label{eq:dampprob}
    \begin{alignat}{3}
        \text{\ref{eq:dampprob}: } & & \max_{\mu\ge0} ~~ & \bar\Gamma(\mu). \tag{\ref{eq:dampprob}} &
    \end{alignat}
\end{problem}

\begin{proposition}[SNR-adaptive damping]\label{prop:damping}
    If all agents have the same FIM, so that $\bar\bz(\mu)=(\bB_\lambda+\mu\bI_L)^{-1}\bc$, and the receive SNR does not depend on $\mu$, then for every $\mu\ge0$,
    \begin{equation}\label{eq:mustar}
        \bar\Gamma(\mu)^2\le\bc^\top\big(\bB_\lambda+\mu^\star\bI_L\big)^{-1}\bc,\qquad \mu^\star=\frac{\trace(\bB_\lambda)}{L\cdot\SNR},
    \end{equation}
    with equality for $\mu=\mu^\star$, which is the unique solution of \ref{eq:dampprob} unless $\bc$ is an eigenvector of $\bB_\lambda$.
    The proof can be found in Appendix~\ref{app:damping}.
\end{proposition}

In \cref{prop:damping}, the KL divergence caused by the noise, $\sigma^2\trace(\bB_\lambda)=\mu^\star\norm{\bar\bz(\mu)}^2$, has the form of a damping term, and thus damping the local problem by $\mu^\star$ is optimal.
Since $\mu^\star$ is inversely proportional to the SNR, the direction approaches the NPG direction at high SNR and the sketched PG direction $\bc$ at low SNR, where
\begin{equation}\label{eq:lowsnr}
    \bar\Gamma(\mu^\star)^2\approx\frac{\norm{\bc}^2}{\mu^\star}=\SNR\cdot\frac{L\norm{\bPhi\bg}^2}{\trace(\bPhi\bF_\lambda\bPhi^\top)}.
\end{equation}
In practice, agent $k$ uses its own damping $\mu_k=\trace(\bB_{k,\lambda})/(L\cdot\SNR)$, which is computed locally, and since the trace is linear, the average of $\mu_k$ over the agents equals $\mu^\star$.

\subsection{Convergence and Linear Speedup}\label{sec:conv}

Following~\cite{agarwal2021pg}, we analyze the update with a constant step size,
\begin{equation}\label{eq:analysisstep}
    \btheta_{t+1}=\btheta_t+\eta\bw_t,\qquad \bw_t=\bPhi_t^\top\widehat\bz_t,
\end{equation}
where $\widehat\bz_t=\frac1K\sum_{k\in[K]}\bz_{t,k}+\bn_t$, and $\bz_{t,k}$ is the exact solution of \eqref{eq:zk} with the empirical PG and FIM of agent $k$.
The KL-normalized step is not considered in the analysis.
Since $\mu_k$ only adds to $\lambda$, we present the analysis for $\mu_k=0$.
All results hold for any orthonormal sketch and, with $\lambda$ replaced by $\lambda+\mu$, for a common damping $\mu_k=\mu$.
Let $\nu_t=\nu_{\btheta_t}$ be the discounted visitation distribution of $\pi_{\btheta_t}$, $d^\star$ the state visitation distribution of an optimal policy $\pi^\star$, and $\mathcal{L}_t(\bw)=\E_{\nu_t}\big[(A^{\pi_{\btheta_t}}-\bw^\top\bpsi_{\btheta_t})^2\big]$ the compatible regression loss.

\begin{assumption}[Standing assumptions]\label{ass:all}
    We make the following assumptions.
    \begin{enumerate}[label=(A\arabic*),leftmargin=*]
        \item\label{ass:smooth} \emph{Bounded and smooth score and bounded reward:} $\norm{\bpsi_\btheta(s,a)}\le\psimax$, $\log\pi_\btheta(a|s)$ is $\beta_\psi$-smooth in $\btheta$, and $|R(s,a)|\le R_{\max}$.
        \item\label{ass:sample} \emph{Sampling:} every agent draws $I$ i.i.d. samples $(s_i,a_i,\widehat A_i)$ with $(s_i,a_i)\sim\nu_t$, $\E[\widehat A_i|s_i,a_i]=A^{\pi_{\btheta_t}}(s_i,a_i)$, and $|\widehat A_i|\le\Amax$, independently across the agents and of the sketch and the noise.
        \item\label{ass:conc} \emph{Concentrability:} $\E_{d^\star\pi^\star}[f^2]\le\Cnu\E_{\nu_t}[f^2]$ for all $t$ and all functions $f$.
        \item\label{ass:noise} \emph{Receiver noise:} $\E[\bn_t|\mathcal{F}_t]=\b0$ and $\E\norm{\bn_t}^2\le\sigma_{\mathrm{n}}^2$, where $\mathcal{F}_t$ is the history up to round $t$ together with the sketch and the samples of round $t$.
    \end{enumerate}
\end{assumption}

The assumptions A1--A3 are standard in the analysis of NPG~\cite{agarwal2021pg,liu2020npg}, and A4 holds for \eqref{eq:rx} with $\sigma_{\mathrm{n}}^2=\max_t\E[L\sigma_t^2]$.
Under A1, $J$ is $L_J$-smooth with $L_J=\beta_\psi R_{\max}/(1-\gamma)^2+2\psimax^2R_{\max}/(1-\gamma)^3$~\cite[Lemma~B.1]{liu2020npg}, which is used only in \cref{cor:linear}.
Two approximation errors appear in the analysis, namely the compatible approximation error $\varepsilon_{\mathrm{bias}}=\sup_t\min_{\bw}\mathcal{L}_t(\bw)$~\cite{agarwal2021pg} and the sketch error
\begin{equation}\label{eq:esk}
    \varepsilon_{\mathrm{sk}}=\sup_t\E_{\bPhi_t}\big[\mathcal{L}_t\big(\bPhi_t^\top\bz_{\bPhi_t}\big)\big]-\min_{\bw}\mathcal{L}_t(\bw),
\end{equation}
where $\bz_{\bPhi}=(\bPhi\bar\bF_t\bPhi^\top+\lambda\bI_L)^{-1}\bPhi\bar\bg_t$ is the sketched solution at the true PG $\bar\bg_t=\E_{\nu_t}[\bpsi A^{\pi_{\btheta_t}}]$ and the true FIM $\bar\bF_t=\E_{\nu_t}[\bpsi\bpsi^\top]$.
The sketch error vanishes for $L=d$ and $\lambda\to0$, since $\bPhi^\top\bz_{\bPhi}$ then minimizes $\mathcal{L}_t$.
For brevity, we write $\varepsilon_{\mathrm{app}}=\varepsilon_{\mathrm{bias}}+\varepsilon_{\mathrm{sk}}$.

\begin{theorem}[Convergence of \AirSNPG]\label{thm:conv}
    Let the assumptions A1--A4 in \cref{ass:all} hold, and let $\mathrm{KL}_0=\E_{s\sim d^\star}\big[\dkl\big(\pi^\star(\cdot|s)\,\Vert\,\pi_{\btheta_0}(\cdot|s)\big)\big]$, $\Xi^2=\psimax^2\Amax^2/\lambda^2+\sigma_{\mathrm{n}}^2$, $\varsigma=2\psimax\Amax(1+\psimax^2/\lambda)$, $\kappa=\psimax^2(\psimax^2+\lambda)/\lambda^2$, and $\omega=4\psimax^5\varsigma(6\psimax^2+\lambda)/\lambda^4$.
    After $T$ rounds with $\eta=\sqrt{2\mathrm{KL}_0/(\beta_\psi\Xi^2T)}$, \AirSNPG satisfies
    \begin{align}\label{eq:conv}
        &J^\star-\frac{1}{T}\sum_{t=0}^{T-1}\E J(\btheta_t)\le\frac{\Xi}{1-\gamma}\sqrt{\frac{2\beta_\psi\mathrm{KL}_0}{T}}\notag\\
        &\quad+\frac{\sqrt{\Cnu}}{1-\gamma}\bigg(\underbrace{\sqrt{\varepsilon_{\mathrm{app}}}}_{\text{approximation/sketch}}+\underbrace{\frac{\kappa\sqrt{\varepsilon_{\mathrm{app}}}}{I}+\frac{\omega}{I^2}}_{\text{local inversion}}\bigg).
    \end{align}
    The proof can be found in Appendix~\ref{app:conv}.
\end{theorem}

In \cref{thm:conv}, the optimization error decays as $1/\sqrt{T}$, as for centralized NPG~\cite{agarwal2021pg}.
Since the error term is affine in the direction $\bw_t$, the zero-mean receiver noise and the zero-mean fluctuation of the local solutions enter the bound only through $\E\norm{\bw_t}^2\le\Xi^2$, as in~\cite{mondal2024improved}.
Therefore, the receiver noise does not appear in the floor and increases the number of rounds by at most a factor of $1+1/\SNR$, since $\sigma_{\mathrm{n}}^2\le\psimax^2\Amax^2/(\lambda^2\SNR)$.
The remaining floor $\sqrt{\Cnu\varepsilon_{\mathrm{app}}}/(1-\gamma)$ consists of the compatible approximation error, which is common to the analyses of NPG with a general parameterization~\cite{agarwal2021pg,liu2020npg,mondal2024improved}, and the sketch error, which results from compressing the uplink to $L\ll d$ symbols.
The local inversion does not add a separate floor, since the leading term of its bias is proportional to the residual of the least-squares fit, which scales the floor by $1+\kappa/I$, and the remaining bias decays as $1/I^2$.
\paragraph*{Linear speedup}
In \cref{thm:conv}, $\Xi^2$ bounds the second moment of the whole direction including its mean, which does not decrease with $K$.
With the $L_J$-smoothness of $J$, the mean is controlled by the ascent of $J$, as in~\cite{mondal2024improved}.
Then, only the variance of the averaged local solutions, which is of order $1/(KI)$, and the squared bias of the local inversion, which is of order $\varepsilon_{\mathrm{app}}/I^2+1/I^4$, remain in the rate term.

\begin{corollary}[Linear speedup]\label{cor:linear}
    Let \cref{ass:all} hold, and let the receive SNR of every round be at least $\SNR$, \ie, $\E[\norm{\bn_t}^2|\mathcal{F}_t]\le\norm{\bar\bz_t}^2/\SNR$.
    Then, with a constant step size and $I\ge I_{\mathrm{inv}}=\sqrt{2\sqrt{\Cnu}\,\omega/((1-\gamma)\varepsilon)}$, the left-hand side of \eqref{eq:conv} is at most $(1+\kappa/I)\sqrt{\Cnu\varepsilon_{\mathrm{app}}}/(1-\gamma)+\varepsilon$ after
    \begin{equation}\label{eq:Nlinear}
        T=\mathcal{O}\bigg(\frac{1+1/\SNR}{(1-\gamma)^2\varepsilon^2}\Big(\frac{1}{KI}+\frac{\varepsilon_{\mathrm{app}}}{I^2}+\frac{1}{I^4}\Big)+\frac{1}{(1-\gamma)\varepsilon}\bigg)
    \end{equation}
    rounds, and with $I=I_{\mathrm{inv}}=\mathcal{O}(\varepsilon^{-1/2})$, every agent needs
    \begin{equation}\label{eq:samples}
        T I=\mathcal{O}\bigg(\Big(1+\frac{1}{\SNR}\Big)\Big(\frac{a_1}{(1-\gamma)^2K\varepsilon^2}+\frac{a_2}{\varepsilon^{3/2}}\Big)\bigg)
    \end{equation}
    samples, where $a_1=\beta_\psi\mathrm{KL}_0\varsigma^2/\lambda^2$ is the constant of the variance, and $a_2$ in \eqref{eq:a2} is the constant of the local inversion, which does not depend on $K$.
    The proof can be found in Appendix~\ref{app:linear}.
\end{corollary}

\cref{cor:linear} shows that \AirSNPG attains linear speedup.
With a fixed $I$, the number of rounds in \eqref{eq:Nlinear} decreases as $1/K$ as long as the variance dominates the bias, \ie, up to $K=\mathcal{O}\big(I/(\varepsilon_{\mathrm{app}}+I^{-2})\big)$ agents, which is $\mathcal{O}(I^3)$ for a small approximation error.
In terms of the target accuracy, \eqref{eq:samples} gives $\mathcal{O}(1/(K\varepsilon^2))$ samples per agent with up to $K=\mathcal{O}(\varepsilon^{-1/2})$ agents.
The total number of samples is then $\mathcal{O}(\varepsilon^{-2})$, which is the order of the best known analysis of centralized NPG~\cite{mondal2024improved}.
The receiver noise multiplies the bound by $1+1/\SNR$ and does not change this range of $K$.
Under the power control \eqref{eq:power}, the SNR condition is not needed, and the proof holds with $1+N_0/P$ in place of $1+1/\SNR$, since \eqref{eq:noisepow} gives $\E\norm{\bn_t}^2\le N_0\sum_{k\in[K]}\E\norm{\bz_k}^2/(K^2P)$.
Beyond this range of $K$, the $\mathcal{O}(\varepsilon^{-3/2})$ term of the local inversion dominates, which is inherent to a single over-the-air transmission of the local solutions.

\begin{figure*}[t]
\centering
\includegraphics{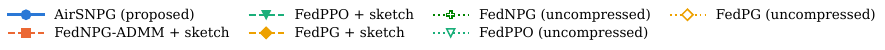}\\[-8pt]
\subfloat[Hopper]{\includegraphics[width=0.24\textwidth]{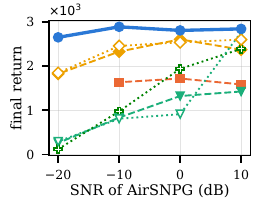}\label{fig:main:hopper}}\hfill
\subfloat[Walker2d]{\includegraphics[width=0.24\textwidth]{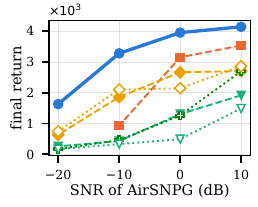}\label{fig:main:walker}}\hfill
\subfloat[Ant]{\includegraphics[width=0.24\textwidth]{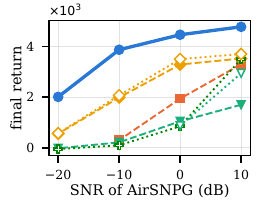}\label{fig:main:ant}}\hfill
\subfloat[Humanoid]{\includegraphics[width=0.24\textwidth]{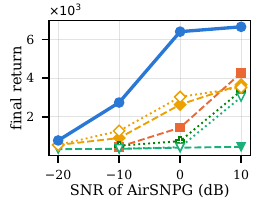}\label{fig:main:humanoid}}\\[-6pt]
\subfloat[Hopper, $0$~dB]{\includegraphics[width=0.24\textwidth]{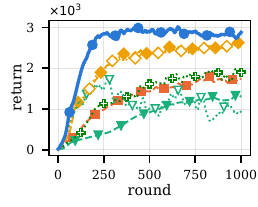}\label{fig:curves:hopper}}\hfill
\subfloat[Walker2d, $0$~dB]{\includegraphics[width=0.24\textwidth]{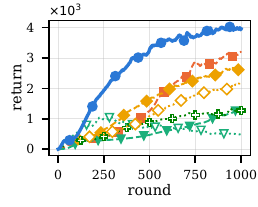}\label{fig:curves:walker}}\hfill
\subfloat[Ant, $0$~dB]{\includegraphics[width=0.24\textwidth]{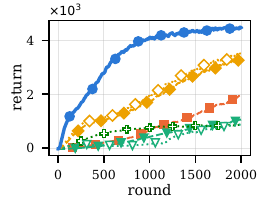}\label{fig:curves:ant}}\hfill
\subfloat[Humanoid, $0$~dB]{\includegraphics[width=0.24\textwidth]{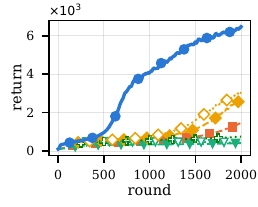}\label{fig:curves:humanoid}}
\caption{Return of \AirSNPG and the baselines with the same transmit energy per round: (a)--(d) final return versus the receive SNR of \AirSNPG, and (e)--(h) return versus round at $0$~dB. Missing points and curves indicate divergence.}
\label{fig:main}
\end{figure*}

\paragraph*{Comparison with over-the-air FedPG}
Over-the-air FedPG~\cite{yang2024otapg} also attains linear speedup over a noisy multiple-access channel.
However, it transmits $d$ symbols per round, and its guarantee is for a stationary point, \ie, $\frac{1}{T}\sum_t\E\norm{\nabla J(\btheta_t)}^2\le\varepsilon$ with $\mathcal{O}(1/(K\varepsilon^2))$ samples per agent for $K=\mathcal{O}(\varepsilon^{-1/2})$.
A stationary point is a weaker criterion than the gap to the optimal return.
With a positive definite FIM, a gap of $\varepsilon$ requires $\E\norm{\nabla J}^2=\mathcal{O}(\varepsilon^2)$, \ie, $\mathcal{O}(1/(K\varepsilon^4))$ samples per agent with the rate of~\cite{yang2024otapg}, and the best known analysis of PG needs $\mathcal{O}(\varepsilon^{-3})$ samples up to logarithmic factors~\cite{yuan2022general}.
In contrast, \AirSNPG bounds the gap to the optimal return with $\mathcal{O}(1/(K\varepsilon^2))$ samples per agent over the same range of $K$ with $L\ll d$ symbols per round.

\section{Numerical Results}\label{sec:num}

In this section, we evaluate \AirSNPG on MuJoCo tasks.

\subsection{Experimental Environments}\label{sec:setup}

\paragraph*{Tasks and policy}
In our experiments, we consider $K=8$ agents with identical environments and four MuJoCo tasks, namely Hopper, Walker2d, Ant, and Humanoid~\cite{todorov2012mujoco}, from Gymnasium~\cite{towers2024gymnasium} (version 5).
Every agent collects $I=1000$ transitions per round for $1000$ rounds on Hopper and Walker2d and for $2000$ rounds on Ant and Humanoid, and all results are averaged over $10$ random seeds.
The final return is the mean return over the last $50$ rounds, and the learning curves are smoothed by a moving average over $20$ rounds.
The policy is a Gaussian multilayer perceptron with two hidden layers of $256$ ReLU units ($512$ for Humanoid) and a tanh output for the mean, which results in $d=69{,}638$, $71{,}948$, $94{,}992$, and $450{,}082$ parameters, respectively.
Every agent estimates the advantages by generalized advantage estimation (GAE)~\cite{schulman2016gae} with $\lambda_{\mathrm{GAE}}=0.95$ and $\gamma=0.99$ and trains its own critic on the $\lambda_{\mathrm{GAE}}$-return by Adam with a learning rate of $3\times10^{-4}$, $10$ epochs, and a minibatch size of $128$.
All NPG-type methods use the KL budget $\delta=0.01$ and the damping $\lambda=0.1$ (for FedNPG-ADMM, its penalty parameter of $0.1$ plays this role).
For \AirSNPG, we use $\Icg=10$, four Hutchinson probes for $\mu_k$, and the Kronecker sketch with $r=24$ ($r=48$ for Humanoid).
This gives $L=939$, $1158$, $1352$, and $5441$ symbols, \ie, $1.2$--$1.6\%$ of $d$, including the state-independent log standard deviations of the Gaussian policy, which are transmitted without sketching.

\paragraph*{Channel}
We set the receive SNR of the aggregate of \AirSNPG to $10$, $0$, $-10$, or $-20$~dB, and all methods transmit with the same energy per round.
Hence, the baselines with $L$ symbols have the same receive SNR as \AirSNPG, whereas the SNR per symbol of a method that transmits $N_{\mathrm{s}}$ symbols per round is lower by $10\log_{10}(N_{\mathrm{s}}/L)$~dB, \eg, by about $19$~dB for FedPG and $29$~dB for FedNPG with over-the-air CG.

\paragraph*{Baselines}
We compare \AirSNPG with the following baselines.
\begin{itemize}[leftmargin=*]
    \item \textbf{Sketched baselines with the same $L$ symbols:} FedNPG-ADMM~\cite{lan2023fednpgadmm}, FedPPO, whose averaged sketched update is scaled to the KL budget $\delta$, and FedPG~\cite{lan2025afedpg}. These baselines use a sketch of the flattened parameter vector that is based on the subsampled randomized Hadamard transform (SRHT)~\cite{tropp2011improved}, which is referred to as the SRHT-type sketch.
    \item \textbf{Uncompressed baselines:} FedPPO and FedPG ($d$ symbols), FedNPG-ADMM ($2d$ symbols), and FedNPG with over-the-air CG ($(1+\Icg)d$ symbols).
\end{itemize}

\begin{figure*}[t]
\centering
\includegraphics{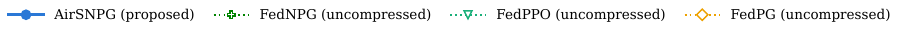}\\[-8pt]
\subfloat[Hopper]{\includegraphics[width=0.24\textwidth]{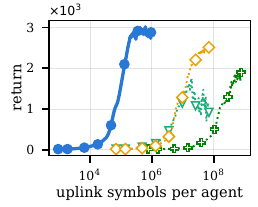}\label{fig:comm:hopper}}\hfill
\subfloat[Walker2d]{\includegraphics[width=0.24\textwidth]{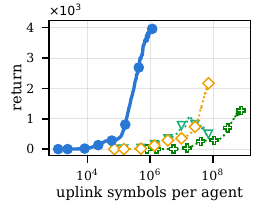}\label{fig:comm:walker}}\hfill
\subfloat[Ant]{\includegraphics[width=0.24\textwidth]{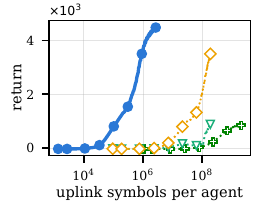}\label{fig:comm:ant}}\hfill
\subfloat[Humanoid]{\includegraphics[width=0.24\textwidth]{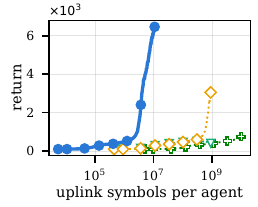}\label{fig:comm:humanoid}}
\caption{Return versus the cumulative number of uplink symbols per agent at $0$~dB.}
\label{fig:comm}
\vspace{-10pt}
\end{figure*}

\subsection{Comparison with the Baselines}\label{sec:baselines}

In \cref{fig:main:hopper,fig:main:walker,fig:main:ant,fig:main:humanoid}, we compare the final return of \AirSNPG and the baselines for various receive SNRs.
\AirSNPG attains the highest final return for every task and SNR, and the gap increases as the SNR decreases on Hopper, Walker2d, and Ant, whereas on Humanoid, the return of all methods decreases considerably at $-10$~dB and below.
The sketched and the uncompressed FedPG attain similar returns, \ie, with the same transmit energy per round, transmitting all $d$ entries of the gradient does not improve the return.
The sketched FedNPG-ADMM diverges at $-20$~dB on every task, and the uncompressed one in every setting, since the dual variables accumulate the receiver noise, and FedNPG with over-the-air CG degrades at $0$~dB and below, since the noise of every received product propagates through the remaining CG iterations.

In \cref{fig:curves:hopper,fig:curves:walker,fig:curves:ant,fig:curves:humanoid}, \AirSNPG attains a higher return than all baselines at every round except the first rounds, \ie, it also converges faster.
Since it transmits $L\ll d$ symbols per round, it reaches a given return with about two orders of magnitude fewer uplink symbols than the uncompressed FedPG and FedPPO, as depicted in \cref{fig:comm}.

\begin{table}[t]
\centering
\caption{Local computation time per agent and round in ms and uplink overhead per round.}
\label{tab:compute}
\footnotesize
\setlength{\tabcolsep}{5pt}
\adjustbox{width=\linewidth}{
\begin{tabular}{lcccccc}
\toprule
Method & Symbols & Tx & Hopper & Walker2d & Ant & Humanoid \\
\midrule
\AirSNPG & $L$ & $1$ & 338 & 345 & 484 & 1489 \\
\AirSNPG with SRHT-type sketch & $L$ & $1$ & 398 & 376 & 536 & 1862 \\
\midrule
FedNPG & $11d$ & $11$ & 300 & 307 & 465 & 1164 \\
FedNPG-ADMM & $2d$ & $1$ & 302 & 307 & 464 & 1176 \\
FedPPO & $d$ & $1$ & 419 & 426 & 577 & 1351 \\
FedPG & $d$ & $1$ & 227 & 240 & 387 & 909 \\
\bottomrule
\end{tabular}
}
\end{table}

In \cref{tab:compute}, we compare the local computation time on one CPU thread, including the collection of the transitions and the training of the critic, and the number of symbols and of sequential over-the-air transmissions (Tx) per round.
Although \AirSNPG additionally computes the sketch and the damping $\mu_k$, its computation time remains close to that of the uncompressed FedNPG, which needs $1+\Icg$ sequential transmissions of $d$ symbols per round.
Moreover, the Kronecker sketch requires less computation than the SRHT-type sketch, since it is applied by two small matrix products per layer rather than to $d$-dimensional vectors.

\subsection{Ablation Study}\label{sec:ablation}

\begin{figure}[t]
\centering
\includegraphics{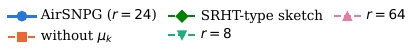}\\[-8pt]
\subfloat[Walker2d]{\includegraphics[width=0.49\columnwidth]{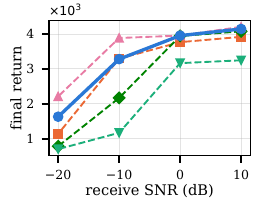}\label{fig:ablation:walker}}\hfill
\subfloat[Ant]{\includegraphics[width=0.49\columnwidth]{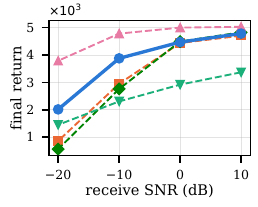}\label{fig:ablation:ant}}
\caption{Final return of \AirSNPG and its variants for various receive SNRs.}
\label{fig:ablation}
\vspace{-10pt}
\end{figure}

In \cref{fig:ablation}, we compare \AirSNPG with its variants on Walker2d and Ant.
Without $\mu_k$, the return decreases at low SNR and is almost unchanged at $0$~dB and above, which agrees with \cref{prop:damping}, since $\mu^\star$ is inversely proportional to the SNR.
With the SRHT-type sketch of the same $L$, the return is similar at $0$~dB and above, as the analysis in \cref{sec:conv} holds for any orthonormal sketch, and lower at $-10$~dB and below, which is consistent with \eqref{eq:lowsnr}: the Kronecker sketch assigns a larger fraction of its coordinates to the small input and output layers, whereas the SRHT-type sketch treats all $d$ parameters equally.
Even with the SRHT-type sketch, the return of \AirSNPG is higher than or comparable to that of the sketched baselines in \cref{fig:main}, which use the same sketch.
Finally, the return increases with $r$, mainly at low SNR, and at $0$~dB and above, $r=24$ is close to $r=64$ with several times fewer symbols.

\subsection{Various Numbers of Agents}\label{sec:agents}

\begin{figure}[t]
\centering
\subfloat[$0$~dB]{\includegraphics[width=0.49\columnwidth]{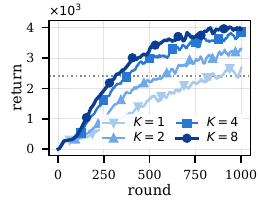}\label{fig:agents:walker0}}\hfill
\subfloat[$-10$~dB]{\includegraphics[width=0.49\columnwidth]{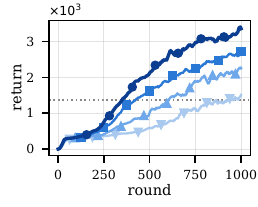}\label{fig:agents:walker10}}
\caption{Return of \AirSNPG on Walker2d for various numbers of agents $K$, where the dotted line is $90\%$ of the best return of one agent.}
\label{fig:agents}
\end{figure}

In \cref{fig:agents}, we depict the return of \AirSNPG on Walker2d for various numbers of agents with a fixed $I$ at $0$ and $-10$~dB.
The number of rounds to reach a given return decreases with $K$ at both SNRs, as stated in \cref{cor:linear}, \eg, by a factor of about $2.5$ for $K=8$ at the dotted line.
The reduction is smaller than $1/K$, since, for a fixed $I$, the variance term $1/(KI)$ in \eqref{eq:Nlinear} decreases with $K$, whereas the remaining terms do not.

\section{Conclusion}\label{sec:conclusion}

In this paper, we proposed \AirSNPG for federated NPG over a noisy wireless uplink.
In \AirSNPG, the inverse is applied before the channel, \ie, every agent solves the NPG problem of a shared layer-wise Kronecker subspace with its own data, and the $L$ coefficients of the local solutions are transmitted in one over-the-air transmission.
We proved that the receiver noise is equivalent to a damping, which each agent sets from the SNR, and that \AirSNPG attains linear speedup over the compressed and noisy uplink.
Specifically, with up to $K=\mathcal{O}(\varepsilon^{-1/2})$ agents, every agent needs $\mathcal{O}(1/(K\varepsilon^{2}))$ samples, \ie, $\mathcal{O}(\varepsilon^{-2})$ samples in total, as for centralized NPG, and beyond this range, the bias of the local inverse dominates.
On four MuJoCo tasks, with an uplink of $1.2$--$1.6\%$ of the policy dimension, \AirSNPG attained a higher return than the baselines with the same uplink and than the uncompressed baselines with the same transmit energy per round.
Reducing the bias of the local inverse by a correction over the rounds, as in FedNPG-ADMM~\cite{lan2023fednpgadmm}, without accumulating the receiver noise, and the extension to heterogeneous agents are left for future work.

\appendices

\section{Proof of \cref{prop:sketchnpg}}\label{app:sketchnpg}

Here, we prove that $\beta\bz^\star$ solves \ref{eq:snpg} and that the lifted direction is optimal within $\range(\bPhi^\top)$.

Since $\bB\succeq\b0$ and $\lambda>0$, we have $\bB_\lambda\succ\b0$, and for every feasible $\bz$, the Cauchy--Schwarz inequality in the inner product $\langle\bu,\bv\rangle=\bu^\top\bB_\lambda\bv$ gives
\begin{equation}\label{eq:appA_cs}
    \begin{split}
    \bc^\top\bz=\big\langle\bB_\lambda^{-1}\bc,\bz\big\rangle&\overset{(a)}{\le}\sqrt{\bc^\top\bB_\lambda^{-1}\bc}\,\sqrt{\bz^\top\bB_\lambda\bz}\\
    &\overset{(b)}{\le}\sqrt{2\delta\,\bc^\top\bB_\lambda^{-1}\bc},
    \end{split}
\end{equation}
where the inequality (a) holds with equality if and only if $\bz$ is a nonnegative multiple of $\bB_\lambda^{-1}\bc$, and the inequality (b) holds from the constraint of \ref{eq:snpg}, with equality if and only if the constraint is active.
Hence, the maximizer is $\bz=\beta\bz^\star$ with $\frac12\beta^2\bz^{\star\top}\bB_\lambda\bz^\star=\delta$, which gives $\beta$ in \eqref{eq:zstar}.
Moreover, since $\bPhi\bPhi^\top=\bI_L$, every $\bw\in\range(\bPhi^\top)$ is written as $\bw=\bPhi^\top\bz$ with $\bz=\bPhi\bw$, for which $\bg^\top\bw=\bc^\top\bz$ and $\bw^\top\bF_\lambda\bw=\bz^\top\bB_\lambda\bz$.
Hence, the problem over $\range(\bPhi^\top)$ is \ref{eq:snpg}, its solution is $\beta\bPhi^\top\bz^\star$, and substituting $\bw=\bPhi^\top\bz^\star$ into \eqref{eq:Gamma} gives
\begin{equation}
    \Gamma(\bPhi^\top\bz^\star)^2=\frac{(\bc^\top\bB_\lambda^{-1}\bc)^2}{\bc^\top\bB_\lambda^{-1}\bB_\lambda\bB_\lambda^{-1}\bc}=\bc^\top\bB_\lambda^{-1}\bc,
\end{equation}
which completes the proof.

\section{Proof of \cref{prop:damping}}\label{app:damping}

Here, we prove \eqref{eq:mustar}.
Let $\bB_\lambda=\bU\bLambda\bU^\top$ with the eigenvalues $b_1,\dots,b_L\ge\lambda$, and let $\tilde c_i$ be the $i$-th entry of $\bU^\top\bc$, so that the entries of $\bU^\top\bar\bz$ are $\tilde c_i/(b_i+\mu)$ for $\bar\bz=(\bB_\lambda+\mu\bI_L)^{-1}\bc$.
Since $\bn$ has zero mean and is independent of $\bar\bz$, and $\E[\bn^\top\bB_\lambda\bn]=\sigma^2\trace(\bB_\lambda)=\mu^\star\norm{\bar\bz}^2$ by the definition of the receive SNR, the numerator and the denominator of \eqref{eq:gammabar} are given by
\begin{align}\label{eq:appF_split}
    \E[\bc^\top\widehat\bz]&=\bc^\top\bar\bz=\sum_{i\in[L]}\frac{\tilde c_i^2}{b_i+\mu},\notag\\
    \E\big[\widehat\bz^\top\bB_\lambda\widehat\bz\big]&=\bar\bz^\top\big(\bB_\lambda+\mu^\star\bI_L\big)\bar\bz=\sum_{i\in[L]}\frac{\tilde c_i^2(b_i+\mu^\star)}{(b_i+\mu)^2}.
\end{align}
With $u_i=|\tilde c_i|\sqrt{b_i+\mu^\star}/(b_i+\mu)$ and $v_i=|\tilde c_i|/\sqrt{b_i+\mu^\star}$, \eqref{eq:appF_split} gives $\bar\Gamma(\mu)^2=(\sum_{i}u_iv_i)^2/\sum_iu_i^2$, so that
\begin{equation}
    \bar\Gamma(\mu)^2\overset{(a)}{\le}\sum_{i\in[L]}v_i^2=\sum_{i\in[L]}\frac{\tilde c_i^2}{b_i+\mu^\star}=\bc^\top\big(\bB_\lambda+\mu^\star\bI_L\big)^{-1}\bc,
\end{equation}
where the inequality (a) holds from the Cauchy--Schwarz inequality, with equality if and only if $u_i=\alpha v_i$ for some $\alpha$ and all $i$ with $\tilde c_i\ne0$, \ie, $(b_i+\mu^\star)/(b_i+\mu)=\alpha$.
This holds for $\mu=\mu^\star$ with $\alpha=1$.
If $\bc$ is not an eigenvector of $\bB_\lambda$, there are indices $i$ and $j$ with $\tilde c_i,\tilde c_j\ne0$ and $b_i\ne b_j$, and $(b_i+\mu^\star)/(b_i+\mu)=(b_j+\mu^\star)/(b_j+\mu)$ implies $(\mu-\mu^\star)(b_i-b_j)=0$, \ie, $\mu=\mu^\star$, which completes the proof.

\section{Proof of \cref{thm:conv}}\label{app:conv}

\subsection{Sampling Error of the Local Solutions}\label{app:lemmas}

\begin{lemma}[Sampling error of averaged local solutions]\label{lem:sampling}
    Let the assumptions A1 and A2 in \cref{ass:all} hold. Conditioned on $\btheta_t$ and $\bPhi_t$, the average $\bar\bz_t=\frac1K\sum_{k\in[K]}\bz_{t,k}$ satisfies
    \begin{align}
        \E\norm{\bar\bz_t-\bz_{\bPhi_t}}^2&\le\frac{2\varsigma^2}{\lambda^2I}\Big(\frac1K+\frac{12\psimax^4}{\lambda^2I}\Big),\label{eq:sampling}\\
        \psimax\norm{\E[\bar\bz_t]-\bz_{\bPhi_t}}&\le\frac{\kappa}{I}\sqrt{\mathcal{L}_t\big(\bPhi_t^\top\bz_{\bPhi_t}\big)}+\frac{\omega}{I^2},\label{eq:samplingbias}
    \end{align}
    where $\varsigma$, $\kappa$, and $\omega$ are defined in \cref{thm:conv}.
\end{lemma}
\begin{IEEEproof}
We fix $\btheta_t$ and $\bPhi=\bPhi_t$ and drop the index $t$.
With the empirical FIM $\widehat\bF_k$ and PG $\widehat\bg_k$ of agent $k$, let $\widehat\bB_k=\bPhi\widehat\bF_k\bPhi^\top+\lambda\bI_L$ and $\widehat\bc_k=\bPhi\widehat\bg_k$, so that $\bz_k=\widehat\bB_k^{-1}\widehat\bc_k$, and let $\bB_\lambda=\bB+\lambda\bI_L$ and $\bc$ be their true counterparts, $\bD_k=\widehat\bB_k-\bB_\lambda$, and $\bee_k=(\widehat\bc_k-\bc)-\bD_k\bz_{\bPhi}$.
Since $\bc=\bB_\lambda\bz_{\bPhi}$ and $\widehat\bB_k^{-1}=\bB_\lambda^{-1}-\widehat\bB_k^{-1}\bD_k\bB_\lambda^{-1}$, we have $\bz_k-\bz_{\bPhi}=\widehat\bB_k^{-1}\bee_k$, and averaging over the agents gives
\begin{equation}\label{eq:appH_split}
    \bar\bz-\bz_{\bPhi}=\underbrace{\bB_\lambda^{-1}\frac1K\sum_{k\in[K]}\bee_k}_{\text{(A)}}-\underbrace{\frac1K\sum_{k\in[K]}\widehat\bB_k^{-1}\bD_k\bB_\lambda^{-1}\bee_k}_{\text{(B)}}.
\end{equation}
With $\bphi_i=\bPhi\bpsi_i$ and the residual $\xi_i=\widehat A_i-\bphi_i^\top\bz_{\bPhi}$ of sample $i$, $\bD_k$ and $\bee_k$ are the averages of the $I$ i.i.d. zero-mean terms $\bX_i=\bphi_i\bphi_i^\top-\bB$ and $\bu_i=\bphi_i\xi_i-\lambda\bz_{\bPhi}$, respectively, where $\norm{\bX_i}\le2\psimax^2$ and $\norm{\bu_i}\le\varsigma$ by the assumptions A1 and A2 and $\norm{\bz_{\bPhi}}\le\psimax\Amax/\lambda$, so that $\E\norm{\bee_k}^2\le\varsigma^2/I$, $\E\norm{\bee_k}^4\le3\varsigma^4/I^2$, and $\E\norm{\bD_k}^4\le48\psimax^8/I^2$.
Since the $\bee_k$ are independent across the agents with zero mean and $\norm{\bB_\lambda^{-1}},\norm{\widehat\bB_k^{-1}}\le1/\lambda$, Jensen's and the Cauchy--Schwarz inequalities give
\begin{align}
    \E\norm{\text{(A)}}^2&\le\frac{\varsigma^2}{\lambda^2KI},\notag\\
    \E\norm{\text{(B)}}^2&\le\frac{\sqrt{\E\norm{\bD_k}^4\E\norm{\bee_k}^4}}{\lambda^4}\le\frac{12\psimax^4\varsigma^2}{\lambda^4I^2},
\end{align}
and $(a+b)^2\le2a^2+2b^2$ gives \eqref{eq:sampling}.
For \eqref{eq:samplingbias}, (A) has zero mean and the agents are identically distributed, so that $\E[\bar\bz]-\bz_{\bPhi}=-\E[\widehat\bB_k^{-1}\bD_k\bB_\lambda^{-1}\bee_k]$, and applying the identity for $\widehat\bB_k^{-1}$ twice more gives
\begin{align}\label{eq:appH_bias}
    \E[\bar\bz]-\bz_{\bPhi}&=-\underbrace{\bB_\lambda^{-1}\E\big[\bD_k\bB_\lambda^{-1}\bee_k\big]}_{\text{(C)}}+\underbrace{\bB_\lambda^{-1}\E\big[(\bD_k\bB_\lambda^{-1})^2\bee_k\big]}_{\text{(D)}}\notag\\
    &\quad-\underbrace{\E\big[\widehat\bB_k^{-1}(\bD_k\bB_\lambda^{-1})^3\bee_k\big]}_{\text{(E)}},
\end{align}
where, since the samples are independent and $\bX_i$ and $\bu_i$ have zero mean, only the products of the terms of the same sample remain in (C) and (D), \ie, $\text{(C)}=\bB_\lambda^{-1}\E[\bX_i\bB_\lambda^{-1}\bu_i]/I$ and $\text{(D)}=\bB_\lambda^{-1}\E[(\bX_i\bB_\lambda^{-1})^2\bu_i]/I^2$.
In (C), $\E[\bX_i]=\b0$ and the assumption A2 give $\E[\bX_i\bB_\lambda^{-1}\bu_i]=\E[\bX_i\bB_\lambda^{-1}\bphi_i\bar\xi_i]$ with $\bar\xi_i=A^{\pi_{\btheta}}(s_i,a_i)-\bphi_i^\top\bz_{\bPhi}$, where $\norm{\bX_i\bB_\lambda^{-1}\bphi_i}\le\psimax(\psimax^2+\lambda)/\lambda$ and $\E[\bar\xi_i^2]=\mathcal{L}(\bPhi^\top\bz_{\bPhi})$.
Hence, the Cauchy--Schwarz and H\"older inequalities give
\begin{align}
    \norm{\text{(C)}}&\le\frac{\psimax(\psimax^2+\lambda)}{\lambda^2I}\sqrt{\mathcal{L}\big(\bPhi^\top\bz_{\bPhi}\big)},\quad\norm{\text{(D)}}\le\frac{4\psimax^4\varsigma}{\lambda^3I^2},\notag\\
    \norm{\text{(E)}}&\le\frac{(\E\norm{\bD_k}^4)^{3/4}(\E\norm{\bee_k}^4)^{1/4}}{\lambda^4}\le\frac{24\psimax^6\varsigma}{\lambda^4I^2},
\end{align}
which give \eqref{eq:samplingbias}.
\end{IEEEproof}

\subsection{Proof of \cref{thm:conv}}\label{app:thmproof}

Let $\mathrm{KL}_t=\E_{s\sim d^\star}\big[\dkl\big(\pi^\star(\cdot|s)\,\Vert\,\pi_{\btheta_t}(\cdot|s)\big)\big]$, let $\E_t[\cdot]$ be the conditional expectation given the history up to round $t$ and $\bPhi_t$, and let $\widetilde\bw_t=\E_t[\bw_t]=\bPhi_t^\top\E_t[\bar\bz_t]$ by the assumption A4.
By the $\beta_\psi$-smoothness of $\log\pi_\btheta$ in the assumption A1, which gives $\mathrm{KL}_t-\mathrm{KL}_{t+1}\ge\eta\E_{d^\star\pi^\star}[\bw_t^\top\bpsi_{\btheta_t}]-\frac{\beta_\psi\eta^2}{2}\norm{\bw_t}^2$, and the performance difference lemma, we have
\begin{align}\label{eq:appH_thm_split}
    (1-\gamma)\big(J^\star-J(\btheta_t)\big)&\le\underbrace{\frac{\mathrm{KL}_t-\mathrm{KL}_{t+1}}{\eta}+\frac{\beta_\psi\eta}{2}\norm{\bw_t}^2}_{\text{(A)}}\notag\\
    &\quad+\underbrace{\E_{d^\star\pi^\star}\big[A^{\pi_{\btheta_t}}-\bw_t^\top\bpsi_{\btheta_t}\big]}_{\text{(B)}},
\end{align}
where, in (A), $\E\norm{\bw_t}^2\le\psimax^2\Amax^2/\lambda^2+\sigma_{\mathrm{n}}^2=\Xi^2$, since $\norm{\bz_{t,k}}\le\psimax\Amax/\lambda$ and $\E[\bar\bz_t^\top\bn_t]=0$ by the assumption A4, and (B) is affine in $\bw_t$, so that the Cauchy--Schwarz inequality and the assumption A3 give $\E_t[\text{(B)}]\le\sqrt{\Cnu\mathcal{L}_t(\widetilde\bw_t)}$.
Since $\mathcal{L}_t(\bw)$ is the second moment of $A^{\pi_{\btheta_t}}-\bw^\top\bpsi_{\btheta_t}$ under $\nu_t$ and $\norm{\bpsi_{\btheta_t}}\le\psimax$, Minkowski's inequality and the bias bound \eqref{eq:samplingbias} of \cref{lem:sampling} give
\begin{align}\label{eq:appH_floor}
    \sqrt{\mathcal{L}_t(\widetilde\bw_t)}&\le\sqrt{\mathcal{L}_t\big(\bPhi_t^\top\bz_{\bPhi_t}\big)}+\psimax\norm{\E_t[\bar\bz_t]-\bz_{\bPhi_t}}\notag\\
    &\le\Big(1+\frac{\kappa}{I}\Big)\sqrt{\mathcal{L}_t\big(\bPhi_t^\top\bz_{\bPhi_t}\big)}+\frac{\omega}{I^2}.
\end{align}
Summing \eqref{eq:appH_thm_split} over the rounds with $\mathrm{KL}_{T}\ge0$, taking expectations, and applying Jensen's inequality with $\E[\mathcal{L}_t(\bPhi_t^\top\bz_{\bPhi_t})]\le\varepsilon_{\mathrm{app}}$ from \eqref{eq:esk}, we have
\begin{align}
    &(1-\gamma)\Big(J^\star-\frac{1}{T}\sum_{t=0}^{T-1}\E J(\btheta_t)\Big)\le\frac{\mathrm{KL}_0}{\eta T}+\frac{\beta_\psi\eta\Xi^2}{2}\notag\\
    &\quad+\sqrt{\Cnu}\Big(\Big(1+\frac{\kappa}{I}\Big)\sqrt{\varepsilon_{\mathrm{app}}}+\frac{\omega}{I^2}\Big),
\end{align}
and the choice of $\eta$ gives \eqref{eq:conv}, which completes the proof.

\section{Proof of \cref{cor:linear}}\label{app:linear}

Let $\varrho=1+1/\SNR$, $\bc_t=\bPhi_t\bar\bg_t$, and $\bB_\lambda=\bPhi_t\bar\bF_t\bPhi_t^\top+\lambda\bI_L$, so that $\bz_{\bPhi_t}=\bB_\lambda^{-1}\bc_t$ and $\nabla J(\btheta_t)=\bar\bg_t/(1-\gamma)$.
Let $V_I=\frac{2\varsigma^2}{\lambda^2I}\big(1+\frac{12\psimax^4}{\lambda^2I}\big)$ be the variance bound of one local solution from \eqref{eq:sampling}, and let $b_t=\norm{\E_t[\bar\bz_t]-\bz_{\bPhi_t}}$ be the bias of round $t$, for which \eqref{eq:samplingbias} and \eqref{eq:esk} give
\begin{equation}\label{eq:appL_bias}
    \E[b_t^2]\le b_I^2=\frac{2\kappa^2\varepsilon_{\mathrm{app}}}{\psimax^2I^2}+\frac{2\omega^2}{\psimax^2I^4}.
\end{equation}
In (A) of \eqref{eq:appH_thm_split}, A2, A4, and the SNR condition give
\begin{equation}\label{eq:appL_w}
    \E_t\norm{\bw_t}^2\le\varrho\Big(\frac{2\norm{\bc_t}^2}{\lambda^2}+2b_t^2+\frac{V_I}{K}\Big),
\end{equation}
where $\norm{\bc_t}^2$ is controlled by the ascent of $J$. Specifically, the $L_J$-smoothness of $J$, $\norm{\bB_\lambda}\le\psimax^2+\lambda$, Young's inequality, and \eqref{eq:appL_w} give, for $\eta\le\eta_0=\lambda^2/(4(1-\gamma)L_J\varrho(\psimax^2+\lambda))$,
\begin{align}
    &\E_tJ(\btheta_{t+1})-J(\btheta_t)\ge\frac{\eta\norm{\bc_t}^2}{4(1-\gamma)(\psimax^2+\lambda)}\notag\\
    &\quad-\frac{\eta(\psimax^2+\lambda)b_t^2}{2(1-\gamma)}-L_J\eta^2\varrho\Big(b_t^2+\frac{V_I}{2K}\Big).
\end{align}
Summing over the rounds with $\E J(\btheta_{T})-J(\btheta_0)\le\Delta J$, taking expectations with \eqref{eq:appL_bias}, using \eqref{eq:appH_floor} for (B), and choosing $\eta=\min\{\eta_0,\sqrt{\mathrm{KL}_0/(\beta_\psi\Sigma_K^2T)}\}$, we have
\begin{align}\label{eq:linear}
    &J^\star-\frac{1}{T}\sum_{t<T}\E J(\btheta_t)\le\frac{1}{1-\gamma}\bigg(2\sqrt{\frac{\beta_\psi\mathrm{KL}_0\Sigma_K^2}{T}}+\frac{C_0}{T}\bigg)\notag\\
    &\quad+\frac{\sqrt{\Cnu}}{1-\gamma}\Big(\Big(1+\frac{\kappa}{I}\Big)\sqrt{\varepsilon_{\mathrm{app}}}+\frac{\omega}{I^2}\Big),
\end{align}
where $\Sigma_K^2=\varrho(V_I/K+c_\lambda b_I^2)$, $c_\lambda=2+2(\psimax^2+\lambda)^2/\lambda^2$, $C_0=\mathrm{KL}_0/\eta_0+4\beta_\psi\varrho(1-\gamma)(\psimax^2+\lambda)\Delta J/\lambda^2$, and $\Delta J=J^\star-J(\btheta_0)$.
For $I\ge I_{\mathrm{inv}}$, the term $\sqrt{\Cnu}\,\omega/((1-\gamma)I^2)$ is at most $\varepsilon/2$, and since $V_I=\mathcal{O}(1/I)$ and $b_I^2=\mathcal{O}(\varepsilon_{\mathrm{app}}/I^2+1/I^4)$, \eqref{eq:linear} gives \eqref{eq:Nlinear}.
With $I=\max\{I_{\mathrm{inv}},12\psimax^4/\lambda^2\}$, we have $V_II\le4\varsigma^2/\lambda^2$, and $C_0I/\varepsilon$ and $b_I^2I/\varepsilon^2$ are of order $\varepsilon^{-3/2}$, which gives \eqref{eq:samples} with $\iota=I_{\mathrm{inv}}\sqrt{\varepsilon}=\sqrt{2\sqrt{\Cnu}\,\omega/(1-\gamma)}$ and
\begin{equation}\label{eq:a2}
    a_2=\frac{(\psimax^2+\lambda)(L_J\mathrm{KL}_0+\beta_\psi\Delta J)\iota}{\lambda^2}+\frac{\beta_\psi\mathrm{KL}_0c_\lambda\kappa^2\varepsilon_{\mathrm{app}}}{\psimax^2(1-\gamma)^2\iota}.
\end{equation}

\bibliographystyle{IEEEtran}
\bibliography{main}

\end{document}